\documentclass[nofootinbib,nobibnotes,groupaddress,preprintnumbers,aps,pre,twocolumn]{revtex4}
\usepackage{tipa,overpic}
\usepackage{color}
\usepackage{bm,epsfig,mathrsfs,amsmath,amssymb,graphicx}
\usepackage{epsfig,amsmath,graphicx,amssymb}
\usepackage{graphicx}
\usepackage{dcolumn}
\usepackage{bm}
\usepackage{xcolor}
\usepackage{ulem}
\newcommand{\PreserveBackslash}[1]{\let\temp=\\#1\let\\=\temp}
\newcolumntype{C}[1]{>{\PreserveBackslash\centering}p{#1}}
\newcolumntype{R}[1]{>{\PreserveBackslash\raggedleft}p{#1}}
\newcolumntype{L}[1]{>{\PreserveBackslash\raggedright}p{#1}}
\usepackage[toc,title,titletoc,header]{appendix}

\date{\today}
\usepackage[colorlinks,citecolor=blue,linkcolor=red]{hyperref}
\begin{document}

\title{Enhancing the performance of quantum Otto engines driven by evolution–pause synthesis}
\author{Dehua Liu$^{1,2}$}
\email{liudehua@hbnu.edu.cn}
\author{Haohan Li$^{1}$}
\author{Biao Xiong$^{1}$}
\author{Chuanjia Shan$^1$}
\affiliation{ $^1\,$College of Physics and Electronic Science, Hubei Normal University, Huangshi 435002, China}
\affiliation{  $^2\,$Department of Physics, Nanchang University,
Nanchang 330031, China}
\begin{abstract} 
We investigate finite-time quantum Otto engines driven by evolution-pause synthesis (EPS), which suppresses nonadiabatic transitions through destructive interference without auxiliary control fields. By tuning the phase accumulated during an intermediate pause, EPS restores the initial populations at the end of the driving strokes. For a single-qubit working medium, we derive analytical expressions for the work output, heat input, and efficiency, and compare EPS with conventional driving and counterdiabatic driving, which is a shortcut to adiabaticity (STA). In the considered parameter regime, EPS recovers the quasistatic work output and standard Otto efficiency while achieving higher output power than the conventional and STA protocols. An interacting two-qubit working medium exhibits similar advantages in output power and efficiency. Our results establish interference engineering as an alternative strategy for improving finite-time quantum heat engines.

\end{abstract}

  \maketitle
\date{\today}

\section{INTRODUCTION}
Quantum Otto engines operating at finite times inevitably face nonadiabatic effects during their unitary driving strokes \cite{Dan20,Cak17,Cha21,Rob14,Pet19,Zheng16FT,Leggio16FT,Chen19FT,Wang19FT,Lee20FT,Jiao21FT,Saryal21FT,Cherubim22FT,Purkait23FT,Purkait24FT, Chen19,Wang24}. When the driving speed increases, the working medium may undergo transitions between instantaneous energy eigenstates, leading to quantum friction and additional energy losses \cite{Pla14,Del12,Den13,Cam14,Abah18,Abah19a,Cak19,Bea16}. Moreover, the resulting energy-basis coherences can influence the subsequent thermalization dynamics and, consequently, the overall thermodynamic performance of the engine \cite{Wat25,Mck25,Kos19,Dan21,Hu21,Kla17,Lin76,Dav74,Bre02,Ali07}. Therefore, suppressing nonadiabatic transitions while maintaining finite-time operation is essential for improving the performance of quantum Otto engines.

To suppress nonadiabatic transitions in finite-time quantum processes, STA have attracted considerable attention \cite{Tor13,Gue19,Born28,Kat50,Zener32,Berry09CD,Chen10cool,Chen10pass,Chen11inv,Masuda10FF,Torrontegui12FF,Sels17LCD,Campbell17Cost,delCampo13CD,Muga09BEC,Guery14Transport}. Among these approaches, counterdiabatic driving provides a direct way to achieve adiabatic evolution at finite speeds by introducing an auxiliary control Hamiltonian that compensates for nonadiabatic couplings \cite{Dem03,Berry09CD,delCampo13CD,Tak13,Che16,Sels17LCD,Cla19}. Such protocols have been applied to quantum heat engines to reduce quantum friction and improve their thermodynamic performance \cite{Del12,Den13,Cam14,Abah18,Abah19a,Cak19,Bea16,Har20,Funo19,Abah20}. However, the additional control Hamiltonian may involve experimentally demanding interactions and incur extra energetic costs, which need to be considered when evaluating the overall performance of the engine \cite{Abah18,Abah19a,Funo19,Abah20}. In thermodynamic applications, this cost has to be deducted from the extracted work and added to the energy input that enters the efficiency. This motivates the search for alternative control strategies that can suppress nonadiabatic transitions without requiring auxiliary counterdiabatic fields.

Recently, the EPS protocol has been proposed as an alternative approach to suppressing nonadiabatic transitions \cite{Zha26EPS}. Unlike STA, this protocol does not rely on auxiliary control fields but introduces an intermediate pause into the driving process. By appropriately choosing the pause position and duration, the relative dynamical phase accumulated during the pause can be tuned. This induces destructive interference between transition amplitudes generated in the two driving stages, thereby suppressing residual transitions at the end of the protocol. This interference-based mechanism offers a promising route to controlling nonadiabatic dynamics without the additional control fields required by conventional counterdiabatic driving.

While EPS has recently been demonstrated as an interference-based shortcut for quantum state transfer, its implications for finite-time quantum thermodynamic cycles remain unexplored. In particular, it is important to clarify how interference-induced suppression of nonadiabatic transitions affects the work output, heat exchange, and efficiency of finite-time Otto cycles, especially when the additional pause duration is taken into account. Moreover, extending this control strategy to interacting multilevel working media provides an opportunity to examine its applicability beyond two-level systems and to explore its advantages in quantum thermodynamic applications \cite{Har20,Ass19,Xia23,Liu24}.

In this paper, we apply the EPS protocol to finite-time quantum Otto engines and investigate its thermodynamic implications. We first formulate the single-qubit model and establish the corresponding descriptions of conventional, STA, and EPS driving, providing an analytical framework for evaluating the work output, heat input, and efficiency. We further extend the analysis to an interacting two-qubit system to examine the applicability of these protocols to multilevel working media, considering only transitions between adjacent energy levels during the isochoric strokes.  Our results demonstrate that the EPS protocol achieves higher output power and efficiency than conventional and STA protocols for both single- and two-qubit engines.

The remainder of this paper is organized as follows. Section \ref{pre} introduces the EPS protocol and counterdiabatic driving. Section \ref{five} describes the finite-time quantum Otto cycle and its four thermodynamic strokes. Section \ref{per} derives analytical expressions for the work output, heat input, and efficiency of the single-qubit engine, followed by a numerical comparison of the three driving schemes. Section \ref{two1} extends the investigation to an interacting two-qubit transverse-field Ising model and examines the corresponding thermodynamic performance. Finally, Sec. \ref{dis} presents the discussion and conclusions. Appendix \ref{appEPS} presents the detailed derivation of the EPS protocol. Appendix \ref{ana} provides analytical expressions for the energy exchanges during the Otto cycle.

\section{PRELIMINARIES}\label{pre}
\subsection{Interference-engineered shortcut to perfect population recovery}

We consider a two-level working medium governed by
the time-dependent Hamiltonian 
\begin{equation}
H_0(t)=\frac{\pi}{2}
\left[
b_z(t)\sigma_z+b_x(t)\sigma_x
\right],
\label{H0}
\end{equation}
where $b_z(t)=1+\left(3/\sqrt{2}-1\right)\kappa(t)$ and $b_x(t)=3\kappa(t)/\sqrt{2}$,
with $\kappa(t)=3(t/\tau)^2-2(t/\tau)^3$. where $b_z(t)=1+(3/\sqrt{2}-1)\kappa(t)$ and $b_x(t)=3\kappa(t)/\sqrt{2}$, with $\kappa(t)=3(t/\tau)^2-2(t/\tau)^3$. Throughout this work, we use natural units with $\hbar=k_B=1$. 
Here, $\tau$ characterizes the duration of the driving protocol, while $\omega(t)=\pi[b_z^2(t)+b_x^2(t)]^{1/2}$ and $\theta(t)=\arctan[b_x(t)/b_z(t)]$ are defined as the instantaneous energy gap and the orientation of the effective field, respectively, and $\sigma_x$ and $\sigma_z$ denote the Pauli matrices. According to the adiabatic theorem \cite{Born28,Kat50}, the system follows the instantaneous eigenstates in the slow-driving limit. At finite driving times, however, nonadiabatic transitions may occur.

An EPS was proposed to achieve perfect population transfer through coherent interference between nonadiabatic transitions, without introducing additional auxiliary control fields \cite{Zener32}. The EPS protocol divides the original driving process into two nonadiabatic stages separated by a pause of duration $t_p$ at $t=t^*$, where $t^*$ denotes the pause position in the original driving schedule. The total evolution operator is given by

\begin{equation}
U_{\mathrm{EPS}}(t,0)=
\begin{cases}
U_0(t,0), & 0\leq t\leq t^*,\\[2mm]
e^{-iH_0(t^*)(t-t^*)}U_1,
& t^*<t\leq t^*+t_p,\\[2mm]
U_0(t-t_p,t^*)U_PU_1,
& t^*+t_p<t\leq \tau+t_p,
\end{cases}
\label{UEPSt}
\end{equation}
where
$U_0(t_2,t_1)=\mathcal{T}_{>}
\exp[-i\int_{t_1}^{t_2}H_0(t')\,dt']$
denotes the propagator under the original driving schedule, with
$\mathcal{T}_{>}$ being the time-ordering operator.
Here, $U_1=U_0(t^*,0)$ and
$U_2=U_0(\tau,t^*)$ describe the first and second nonadiabatic driving stages, respectively.

\begin{figure}
 \begin{overpic}[width=5.8cm]{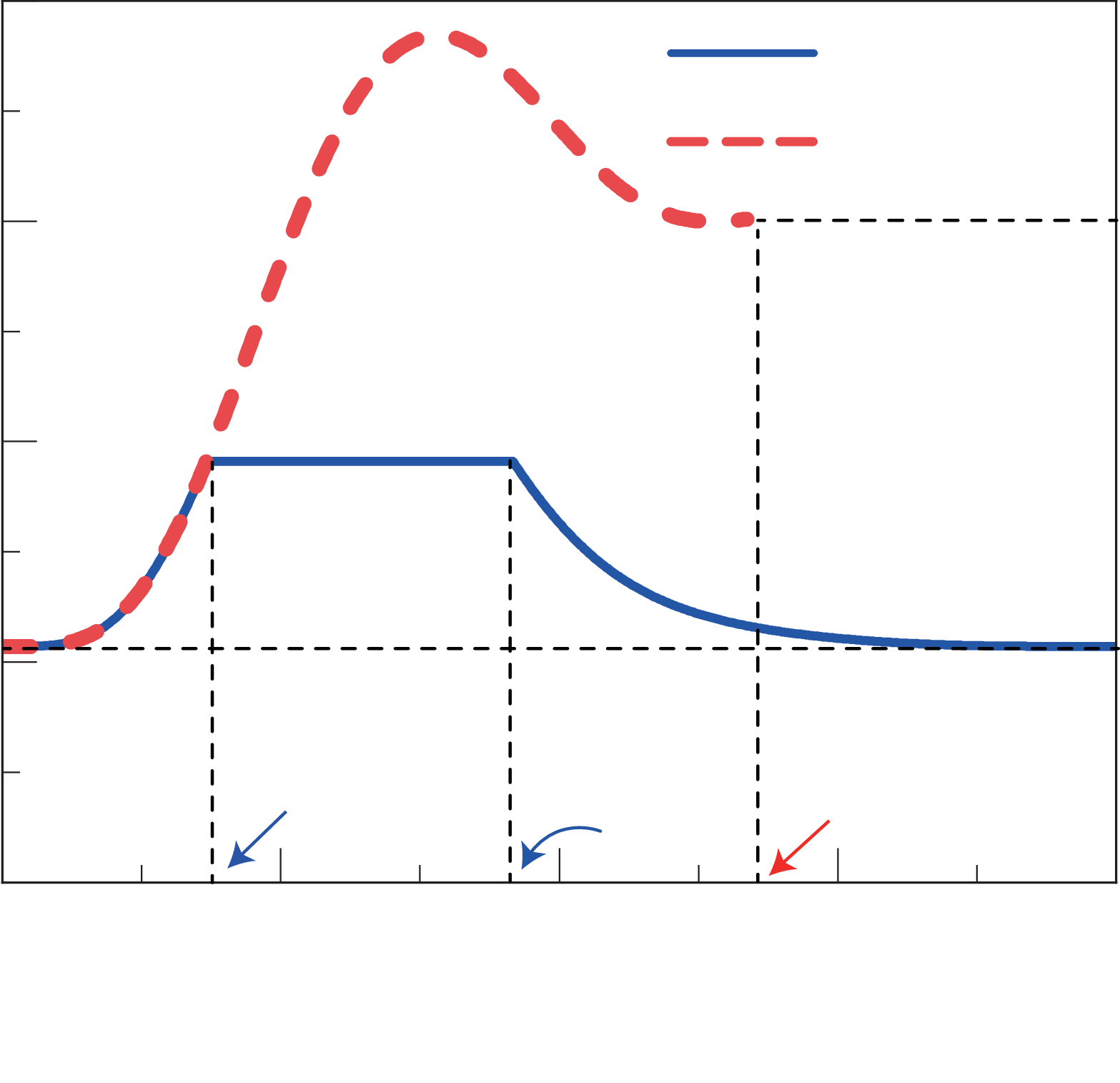}
\put(-20,102){\scalebox{1.0}{(a)}}
\put(76,82.5){\scalebox{0.9}{Con}}
\put(76,90.5){\scalebox{0.9}{EPS}}
\put(23,23){\scalebox{0.8}{$\textcolor{blue}{0.304}$}}
\put(54.5,23){\scalebox{0.8}{$\textcolor{blue}{0.760}$}}
\put(73.5,23){\scalebox{0.8}{$\textcolor{red}{1.2}$}}
\put(-1,13){\scalebox{1.0}{$0$}}
\put(18,13){\scalebox{1.0}{$0.415$}}
\put(44,13){\scalebox{1.0}{$0.830$}}
\put(68.5,13){\scalebox{1.0}{$1.245$}}
\put(94,13){\scalebox{1.0}{$1.660$}}
\put(-15,16){\scalebox{1.0}{$-0.48$}}
\put(-15,36){\scalebox{1.0}{$-0.46$}}
\put(-15,55.5){\scalebox{1.0}{$-0.44$}}
\put(-15,75.5){\scalebox{1.0}{$-0.42$}}
\put(-15,95){\scalebox{1.0}{$-0.40$}}
\put(48,5){\scalebox{1.3}{$\tau$}}
\put(-22,50){\rotatebox{90}
{\scalebox{1.1}{$\langle n(t)\rangle$}}}
\end{overpic}
 \begin{overpic}[width=6.4cm]{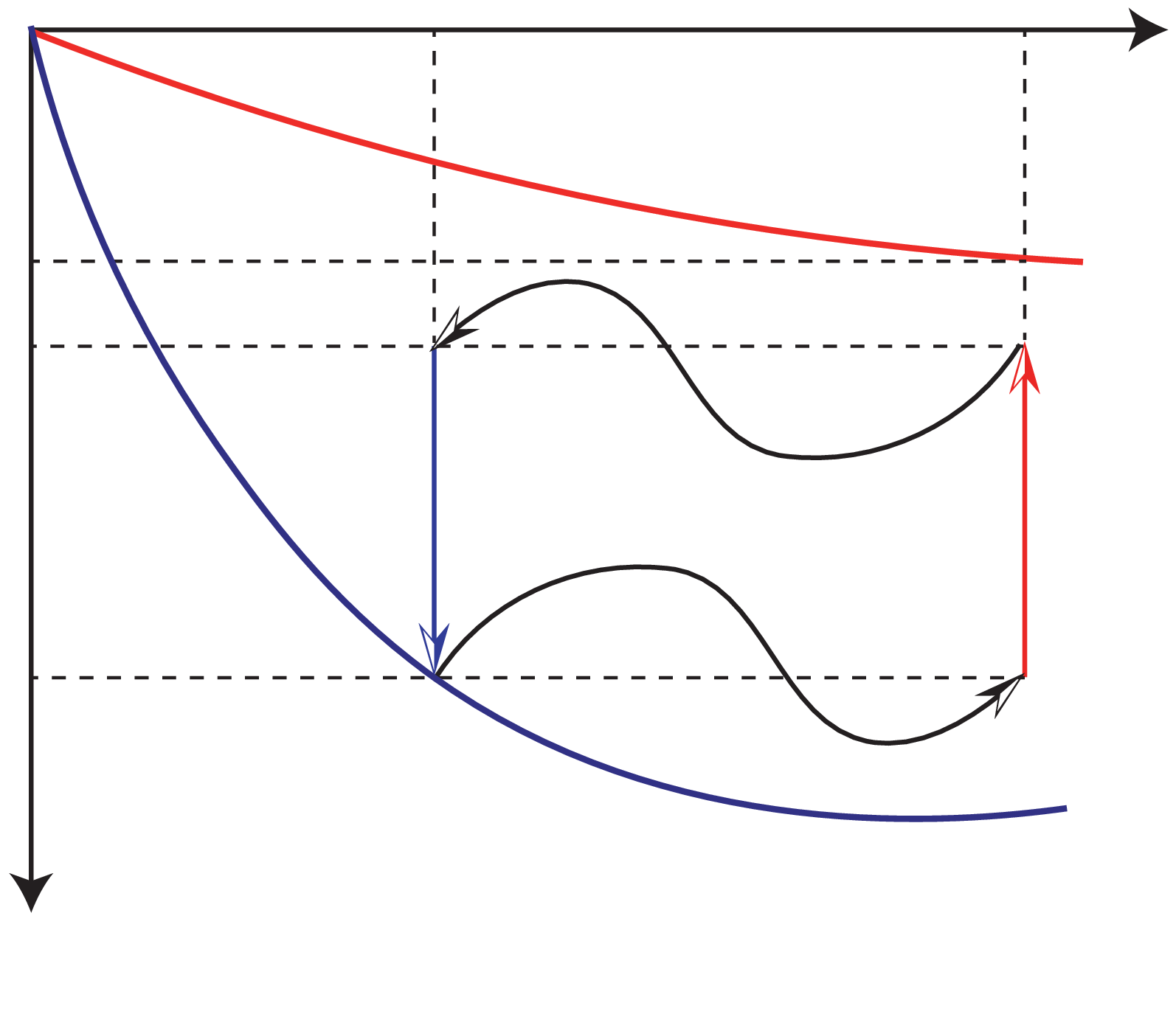}
 \put(-15,89){\scalebox{1.0}{(b)}}
  \put(-1,2){\scalebox{1.1}{$\langle n\rangle$}}
 \put(-11,28){\scalebox{0.8}{$\langle n_c\rangle^{eq}$}}
 \put(-11,56){\scalebox{0.8}{$\langle n({t_2)}\rangle$}}
 \put(-11,64){\scalebox{0.8}{$\langle n_h\rangle^{eq}$}}
\put(33.5,85){\scalebox{1.2}{$\omega_c$}}
\put(84,85){\scalebox{1.2}{$\omega_h$}}
\put(101,82.5){\scalebox{1.4}{$\omega$}}
\put(93,63){\scalebox{1.0}{$\beta_h$}}
\put(93,16){\scalebox{1.0}{$\beta_c$}}
\put(33,23){\scalebox{1.0}{A}}
\put(31.5,57){\scalebox{1.0}{D}}
\put(87,23){\scalebox{1.0}{B}}
\put(87.5,57){\scalebox{1.0}{C}}
\end{overpic}
\caption{(a) Time evolution of the average population $\langle n(t)\rangle$ under the EPS protocol (blue solid) and conventional finite-time driving (red dashed). Parameters are $b_x(0)=0$, $b_x(\tau)=1,$ $b_z(0)=b_z(\tau)=3/\sqrt{2}$, $\omega_h=3\pi$, $\beta_c=1$, $\tau=1.2$, $t^*=0.304$, and $t_p=0.456$. (b) Schematic diagram of the two-level quantum Otto cycle operating between hot and cold thermal baths at inverse temperatures $\beta_h$ and $\beta_c$ in the $(\omega,\langle n\rangle)$ plane. The cycle consists of two unitary strokes (A $\rightarrow$ B and C $\rightarrow$ D) and two isochoric strokes (B $\rightarrow$ C and D $\rightarrow$ A). The red and blue curves represent the hot- and cold-bath Gibbs equilibrium values of average population $\langle n\rangle$, respectively. }
	\label{model}
\end{figure}

During the intermediate pause, the Hamiltonian remains fixed at $H_0(t^*)$. Consequently, the corresponding evolution operator in the instantaneous energy eigenbasis is
\begin{equation}
U_P=e^{-iH_0(t^*)t_p}
=
\begin{pmatrix}
e^{-i\omega^*t_p/2} & 0\\
0 & e^{i\omega^*t_p/2}
\end{pmatrix},
\label{UP}
\end{equation}
where $\omega^*=\omega(t^*)$ denotes the energy gap at the pause position. During this interval, the two instantaneous energy eigenstates accumulate a relative dynamical phase
$\omega^*t_p$. This phase is tuned to control the interference between the transition amplitudes generated during the two nonadiabatic stages, enabling their destructive interference and thereby suppressing the final nonadiabatic transition. The total evolution operator of the EPS protocol is therefore given by $U_{\mathrm{EPS}}=U_2U_PU_1$, and the corresponding total driving duration is
$\tau_{\mathrm{EPS}}=\tau+t_p$.

For an initial state $\rho_i$, the density matrix at an arbitrary time $t$ is given by $\rho(t)=U_{\mathrm{EPS}}(t,0)\rho_iU_{\mathrm{EPS}}^\dagger(t,0)$, where $U_{\mathrm{EPS}}(t,0)$ is the time-dependent propagator defined above. For an initial Gibbs state, which is diagonal in the instantaneous energy eigenbasis, perfect population recovery is achieved when the net nonadiabatic transition probability vanishes, ensuring that the final populations in the instantaneous energy eigenbasis match their initial values. This condition can be expressed as
\begin{equation}
\xi_{\mathrm{EPS}}
=\left|\langle e(\tau_{\mathrm{EPS}})|U_{\mathrm{EPS}}|g(0)\rangle\right|^2=0,
\label{EPS}
\end{equation}
where $|g(0)\rangle$ and $|e(\tau_{\mathrm{EPS}})\rangle$ denote the initial ground state and final excited state, respectively.

To satisfy Eq. (\ref{EPS}), the transition probabilities of the two nonadiabatic stages must match, namely, $\xi_1=\xi_2$, where $\xi_1=|\langle e(t^*)|U_1|g(0)\rangle|^2$ and $\xi_2=|\langle e(\tau_{\mathrm{EPS}})|U_2|g(t^*+t_p)\rangle|^2$. This matching condition determines the pause position $t^*$, while the corresponding pause duration $t_p$ follows from the destructive-interference condition.
\begin{equation}
t_p=\frac{1}{\omega^*}
\left[
\arg\left(-\frac{v_{21}u_{11}}{v_{22}u_{21}}\right)
+2\pi n
\right],
\qquad n\in\mathbb Z,
\label{tp}
\end{equation}
where $u_{ij}$ and $v_{ij}$ denote the matrix elements of $U_1$ and $U_2$ in the corresponding instantaneous energy eigenbases, respectively. The integer $n$ is chosen to yield the shortest nonnegative pause duration.
The detailed derivation is provided in Appendix \ref{appEPS}.

To assess the EPS protocol, we compare the average population dynamics of an initially thermalized working medium under conventional and EPS driving, as shown in Fig. \ref{model}(a). The average population is defined as
$\langle n(t)\rangle=
[\langle e(t)|\rho(t)|e(t)\rangle
-\langle g(t)|\rho(t)|g(t)\rangle]/{2}$,
where $|e(t)\rangle$ and $|g(t)\rangle$ denote the instantaneous excited and ground states, respectively, and $\rho(t)$ is the density matrix obtained from the corresponding time-evolution operator. Both protocols start from the same Gibbs state and exhibit identical evolution during the initial driving stage. Under conventional driving, nonadiabatic transitions lead to a deviation of the final average population from its initial equilibrium value. In contrast, the EPS protocol introduces an intermediate pause at $t=t^*$, during which the average population remains unchanged. The subsequent driving stage restores the average population to its initial equilibrium value through destructive interference between nonadiabatic transitions.

\subsection{Counterdiabatic driving}
For comparison with the EPS protocol, we consider the counterdiabatic driving scheme, in which an auxiliary control term is added to the original Hamiltonian to suppress nonadiabatic transitions. The total Hamiltonian is given by
\begin{equation}
H_{\mathrm{STA}}(t)=H_0(t)+H_{\mathrm{CD}}(t),
\end{equation}
where $H_{\mathrm{CD}}(t)$ denotes the counterdiabatic term. For a nondegenerate system, it takes the form~\cite{Cak19,Berry09CD}.
\begin{equation}
H_{\mathrm{CD}}(t)
=i\sum_n\left[
|\partial_t n(t)\rangle\langle n(t)|
-\langle n(t)|\partial_t n(t)\rangle
|n(t)\rangle\langle n(t)|
\right],
\end{equation}
where $|n(t)\rangle$ are the instantaneous eigenstates of $H_0(t)$. The counterdiabatic term eliminates transitions between these instantaneous eigenstates, ensuring adiabatic population dynamics over a finite driving time.  

For the Hamiltonian in Eq.~(\ref{H0}), the counterdiabatic term is given by $H_{\mathrm{CD}}(t)=\frac{\dot{\theta}(t)}{2}\sigma_y$ ~\cite{Cak19,Berry09CD}, which can be expressed as
\begin{equation}
H_{\mathrm{CD}}(t)
=\frac{3\dot{\kappa}(t)}{2\sqrt{2}\left[b_z^2(t)+b_x^2(t)\right]}\,\sigma_y.
\end{equation}

Since $\dot{\kappa}(0)=\dot{\kappa}(\tau)=0$, the counterdiabatic control vanishes at both endpoints of the stroke.

\section{Quantum Otto engine } \label{five}

We consider a finite-time quantum Otto engine with a single qubit as the working medium, as illustrated in Fig.~\ref{model}(b). A quantum Otto cycle consists of two unitary driving strokes, during which the energy gap of the working medium is varied, and two isochoric strokes, during which the system exchanges heat with hot and cold reservoirs, respectively~\cite{Quan07QHE,Kos14QT}. The four strokes are performed successively: unitary compression, isochoric heating, unitary expansion, and isochoric cooling. The four stages are described below.

(i) \textit{Unitary compression stroke $(\mathrm{A}\rightarrow\mathrm{B})$}: At the beginning of the cycle ($t_0=0$), the working medium is prepared in the Gibbs state $\rho(t_0)=\rho_A=e^{-\beta_c H_c}/Z_c$, where $\beta_c$ denotes the inverse temperature of the cold reservoir and $Z_c=\mathrm{Tr}(e^{-\beta_c H_c})$ is the corresponding partition function. The system is then decoupled from the reservoirs and undergoes a finite-time compression governed by the time-dependent Hamiltonian $H_{ch}(t)=H_0(t)$, which connects $H_c=H_0(0)$ to $H_h=H_0(\tau_{ch})$. Owing to the unitary
dynamics, the state at the end of the stroke is
\begin{equation}
\rho(t_1)=U_{ch}\rho(t_0)U_{ch}^{\dagger}.
\end{equation}

Here, $U_{ch}=\mathcal{T}_>\exp[-i\int_0^{\tau_{ch}} H_{ch}(t)\,dt]$ for the conventional Otto protocol, where $\tau_{ch}$ denotes the duration of the original compression schedule, excluding the EPS pause.
Since the compression stroke is completed within a finite time, nonadiabatic transitions may occur, generating coherence in the instantaneous energy eigenbasis. In contrast, the STA-Otto protocol suppresses these transitions by introducing an auxiliary counterdiabatic term, with $U_{ch}=\mathcal{T}_>\exp[-i\int_0^{\tau_{ch}}H_{\rm STA}(t)\,dt]$. For the EPS-Otto protocol, the evolution operator is $U_{ch}=U_{\rm EPS}$, and the compression lasts $\tau_{ch}+t_p$. Hence $t_1=\tau_{ch}$ for the conventional and STA protocols, whereas $t_1=\tau_{ch}+t_p$ for the EPS protocol.

(ii) \textit{Isochoric heating stroke $(\mathrm{B}\rightarrow\mathrm{C})$}: During this stage, the working medium is coupled to a hot reservoir at inverse temperature $\beta_h$, while its Hamiltonian remains fixed at $H_h$. Under the weak-coupling Born-Markov approximation and the secular approximation, the evolution of the reduced density matrix is governed by the Lindblad master equation \cite{Lin76,Dav74,Bre02,Ali07,Riv12},
\begin{equation}
\frac{d\rho}{dt}
=-i[H_h,\rho]
+\sum_{i\neq j}\Gamma_{ij}^{h}
\left[
L_{ij}\rho L_{ij}^{\dagger}
-\frac{1}{2}\left\{L_{ij}^{\dagger}L_{ij},\rho\right\}
\right],
\label{mast}
\end{equation}
where $L_{ij}=|i\rangle\langle j|$ denotes the transition operator from the energy eigenstate $|j\rangle$ to $|i\rangle$, and $\Gamma_{ij}^{h}$ is the corresponding transition rate. In this work, we adopt the rate model $\Gamma_{ij}^{h}=\gamma_h[1+e^{\beta_h(\varepsilon_i^h-\varepsilon_j^h)}]^{-1}$ \cite{Liu24}. Here, $\gamma_h$ is the transition-rate constant and $\varepsilon_i^h$ denotes the energy eigenvalue associated with $|i\rangle$ under $H_h$.  The hot isochoric stroke lasts for a duration $\tau_h=t_2-t_1$, during which the working medium evolves from $\rho(t_1)$ to $\rho(t_2)$. Here, $t_2$ denotes the end of the hot isochoric stroke.


(iii) \textit{Unitary expansion stroke $(\mathrm{C}\rightarrow\mathrm{D})$}: Following the heating stroke, the working medium is isolated from the hot reservoir, and the Hamiltonian is varied from $H_h$ to $H_c$. For the conventional and STA protocols the expansion lasts $\tau_{hc}=\tau_{ch}$, whereas for the EPS protocol $\tau_{hc}=\tau_{ch}+t_p$. The expansion is implemented by reversing the driving schedule of the compression stroke, such that $H_{hc}(t)=H_{ch}(t_2+t_3-t)$, so that the energy gap decreases from $\omega_h\equiv\omega(\tau_{ch})$ to $\omega_c\equiv\omega(0)$ and, for the EPS protocol, the intermediate pause is reversed as well. The density matrix at the end of this stroke is given by
\begin{equation}
\rho(t_3)=U_{hc}\rho(t_2)U_{hc}^{\dagger}.
\label{eq}
\end{equation}

Here, $U_{hc}=\mathcal{T}_>\exp[-i\int_{t_2}^{t_3}H_{hc}(t)\,dt]$ for the conventional Otto engine, while $U_{hc}=\mathcal{T}_>\exp[-i\int_{t_2}^{t_3}H^{hc}_{\rm STA}dt]$ for the STA-Otto protocol, where $H^{hc}_{\rm STA}(t)=H_{hc}(t)+H^{hc}_{\rm CD}(t)$. For the EPS-Otto protocol, the expansion propagator is $U_{hc}=(U_{\mathrm{EPS}})^{T}$, where the transpose is taken in the fixed $\sigma_z$ basis in which $H_0(t)$ is real and symmetric.

(iv) \textit{Isochoric cooling stroke $(\mathrm{D}\rightarrow\mathrm{A})$}: During the cold isochoric stroke, the working medium is coupled to a cold reservoir at inverse temperature $\beta_c$, while the Hamiltonian remains fixed at $H_c$. Its dissipative evolution is governed by Eq.~(\ref{mast}), with $\gamma_h$, $H_h$, and $\beta_h$ replaced by $\gamma_c$, $H_c$, and $\beta_c$, respectively. The corresponding transition rates are $\Gamma_{ij}^{c}
=\gamma_c[1+e^{\beta_c(\varepsilon_i^c-\varepsilon_j^c)}]^{-1}.$
This stroke drives the working medium back toward its initial cold equilibrium state $\rho_A$. 
Thermalization is considered complete when the quantum relative entropy between the evolving state and $\rho_A$ falls below a prescribed numerical tolerance: $\mathcal{D}(\rho(t)\Vert\rho_A)\leq 10^{-5},$
where $\mathcal{D}(\rho\Vert\sigma)
=\mathrm{Tr}\left[\rho(\ln\rho-\ln\sigma)\right].$
The cooling time $\tau_c$ is defined as the first time at which this condition is satisfied. This threshold serves as a numerical stopping criterion rather than an exact equilibrium condition.
The total cycle duration depends on the driving protocol. For the conventional and STA protocols, it is $\tau_{\mathrm{cyc}}
=\tau_h+2\tau_{ch}+\tau_c.$
For the EPS protocol, the pause is included in both unitary strokes, giving $\tau_{\mathrm{cyc}}
=\tau_h+2(\tau_{ch}+t_p)+\tau_c.$
These definitions account for the additional time required by EPS when comparing the output power of the three protocols.

\section{THERMODYNAMIC PERFORMANCE OF A SINGLE QUBIT QUANTUM HEAT ENGINE}
\subsection{Performance measures}\label{per}

Using the density-matrix dynamics established in Sec. \ref{five}, we characterize the thermodynamic performance of the three protocols in terms of the net work output per cycle, $-\langle \mathrm{w}_{\mathrm{tot}}\rangle$, and the heat absorbed from the hot reservoir, $\langle q_h\rangle$. Here, $\mathcal{A}$, $\mathcal{B}$, and $\mathcal{C}$ denote the conventional finite-time Otto cycle, the STA-Otto cycle based on counterdiabatic driving, and the EPS-Otto cycle, respectively.

For the conventional four-stroke Otto engine, the total work is performed during the two unitary strokes, namely, compression and expansion. The resulting net work output is
\begin{align}
-\langle\mathrm{w_{tot}}\rangle_{\mathcal{A}}&=(\langle n(t_2)\rangle_{\mathcal{A}} - \langle n(t_0)\rangle) (\omega_h - \omega_c) \nonumber \\
&\quad+ 2(\langle n(t_0)\rangle\omega_h 
 + \langle n(t_2)\rangle_{\mathcal{A}}\omega_c)\zeta_{dr} + 2\omega_c\xi_{hc}, \label{wf}
\end{align}
where $\langle n(t_i)\rangle=\langle e(t_i)|\rho(t_i)|e(t_i)\rangle
-\langle g(t_i)|\rho(t_i)|g(t_i)\rangle/2$
denotes the average population at time $t_i$, and $\langle n(t_2)\rangle_{\mathcal{X}}$ is evaluated using the state $\rho_{\mathcal{X}}(t_2)$ associated with protocol $\mathcal{X}\in\{\mathcal{A},\mathcal{B},\mathcal{C}\}$.
The parameter $\zeta_{dr}
=|\langle e(t_1)|U_{ch}|g(t_0)\rangle|^2
=|\langle e(t_3)|U_{hc}|g(t_2)\rangle|^2$
characterizes the nonadiabatic transition probability during the unitary strokes of the conventional protocol \cite{Ass19}. The coherence-dependent contribution is characterized by $\xi_{hc}=\mathrm{Re}
\left[
U_{hc}^{gg}\rho_{ge}(t_2)(U_{hc}^{ge})^*
\right],$
where $U_{hc}^{gg}=\langle g(t_3)|U_{hc}|g(t_2)\rangle$,  $U_{hc}^{ge}=\langle g(t_3)|U_{hc}|e(t_2)\rangle,$
and $\rho_{ge}(t_2)=\langle g(t_2)|\rho(t_2)|e(t_2)\rangle$.

The work output in Eq. (\ref{wf}) can be decomposed into three contributions, $-\langle \mathrm{w}_{\mathrm{tot}}\rangle_{\mathcal A}
=\langle \mathrm{w}_{\mathrm{qua}}\rangle
+\langle \mathrm{w}_{\mathrm{fri}}\rangle
+\langle \mathrm{w}_{\mathrm{coh}}\rangle,$
with $\langle \mathrm{w}_{\mathrm{qua}}\rangle
=(\langle n(t_2)\rangle_{\mathcal A}
-\langle n(t_0)\rangle)(\omega_h-\omega_c)$, $\langle \mathrm{w}_{\mathrm{fri}}\rangle
=2(\langle n(t_0)\rangle\omega_h
+\langle n(t_2)\rangle_{\mathcal A}\omega_c)
\zeta_{dr}$, and $\langle \mathrm{w}_{\mathrm{coh}}\rangle
=2\omega_c\xi_{hc}$.
The first term represents the quasistatic contribution, whereas the latter two describe corrections arising from finite-time driving. In particular, nonadiabatic transitions give rise to the internal-friction contribution, while energy-basis coherence modifies the extracted work.

Under ideal control conditions, the nonadiabatic transition contributions vanish in both the STA-Otto and EPS-Otto protocols, provided that the driving time satisfies Eq.~(\ref{tp}).
 Consequently, their net work outputs reduce to the quasistatic population contribution:
\begin{align}
-\langle \mathrm{w}_{\mathrm{tot}}\rangle_{\mathcal{B},\mathcal{C}}
=
\big(\langle n(t_2)\rangle_{\mathcal{B},\mathcal{C}}-\langle n(t_0)\rangle\big)
(\omega_h-\omega_c),
\label{wbc}
\end{align}

The heat absorbed from the hot reservoir is determined by the change in internal energy during the hot isochoric stroke. In the conventional Otto cycle, the absorbed heat is given by
\begin{align}
\langle q_h\rangle_{\mathcal{A}}
=&\left[\langle n(t_2)\rangle_{\mathcal{A}}
-\langle n(t_0)\rangle(1-2\zeta_{dr})\right]\omega_h.
\label{qh}
\end{align}

\begin{figure}
 \begin{overpic}[width=5.5cm]{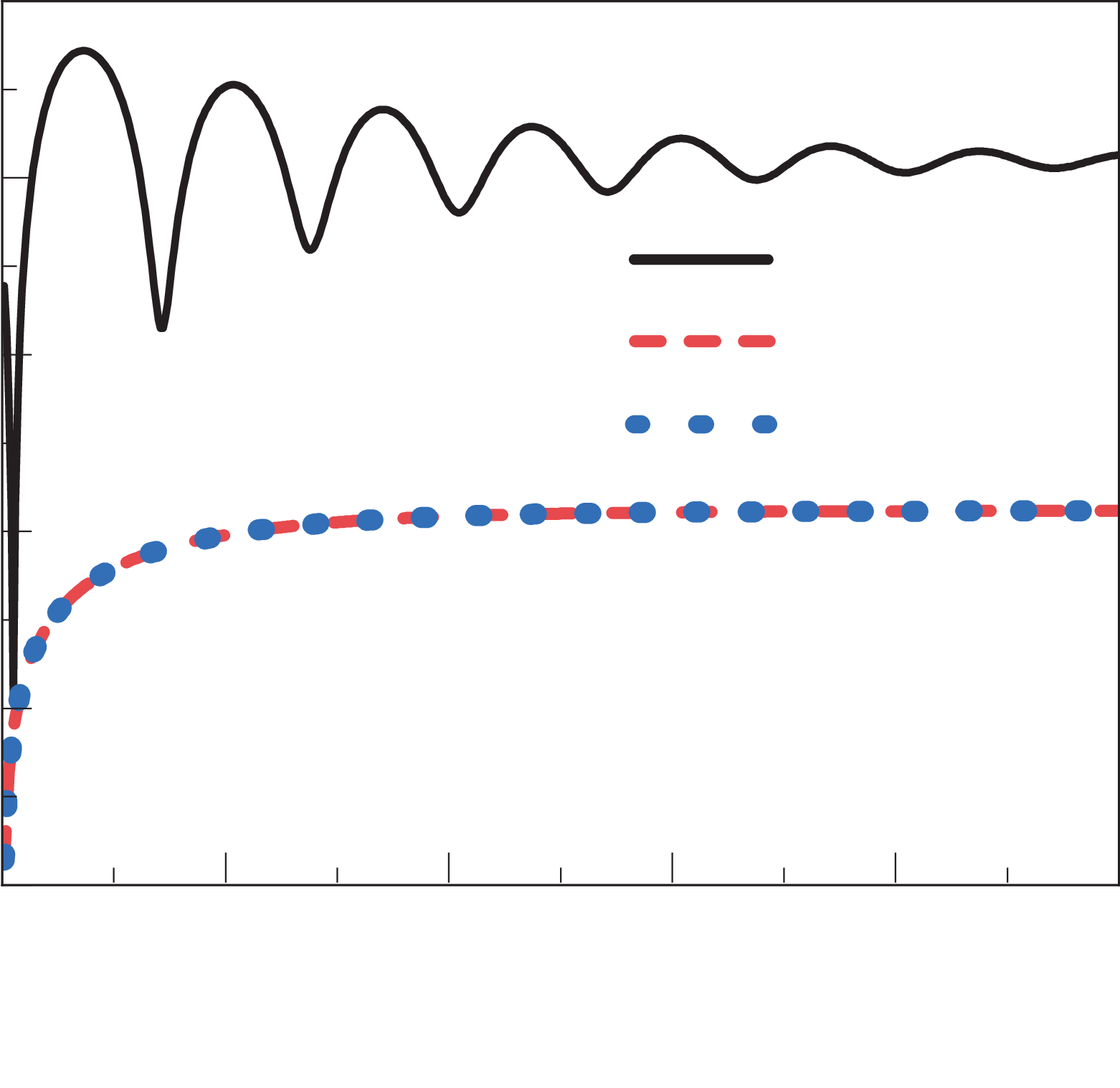}
\put(-25,102){\scalebox{1.2}{(a)}}
\put(-17,55){\rotatebox{90}
{\scalebox{1.4}{$\tau_c$}}}
\put(-5,17){\scalebox{1.1}{$0$}}
\put(-5,32){\scalebox{1.1}{$2$}}
\put(-5,48){\scalebox{1.1}{$4$}}
\put(-5,63){\scalebox{1.1}{$6$}}
\put(-5,79.5){\scalebox{1.1}{$8$}}
\put(-8,94){\scalebox{1.1}{$10$}}
\put(-2,12){\scalebox{1.1}{0}}
\put(16,12.5){\scalebox{1.1}{1.0}}
\put(36,12.5){\scalebox{1.1}{2.0}}
\put(56,12.5){\scalebox{1.1}{3.0}}
\put(76,12.5){\scalebox{1.1}{4.0}}
\put(95,12.5){\scalebox{1.1}{5.0}}
\put(46,5){\scalebox{1.4}{$\tau_h$}}
\put(73,57.5){\scalebox{0.95}{$S_{\mathcal{C}}$}}
\put(73,65){\scalebox{0.95}{$S_{\mathcal{B}}$}}
\put(73,72.5){\scalebox{0.95}{$S_{\mathcal{A}}$}}
 \end{overpic}
 \hspace{0.4in}
 \begin{overpic}[width=5.5cm]{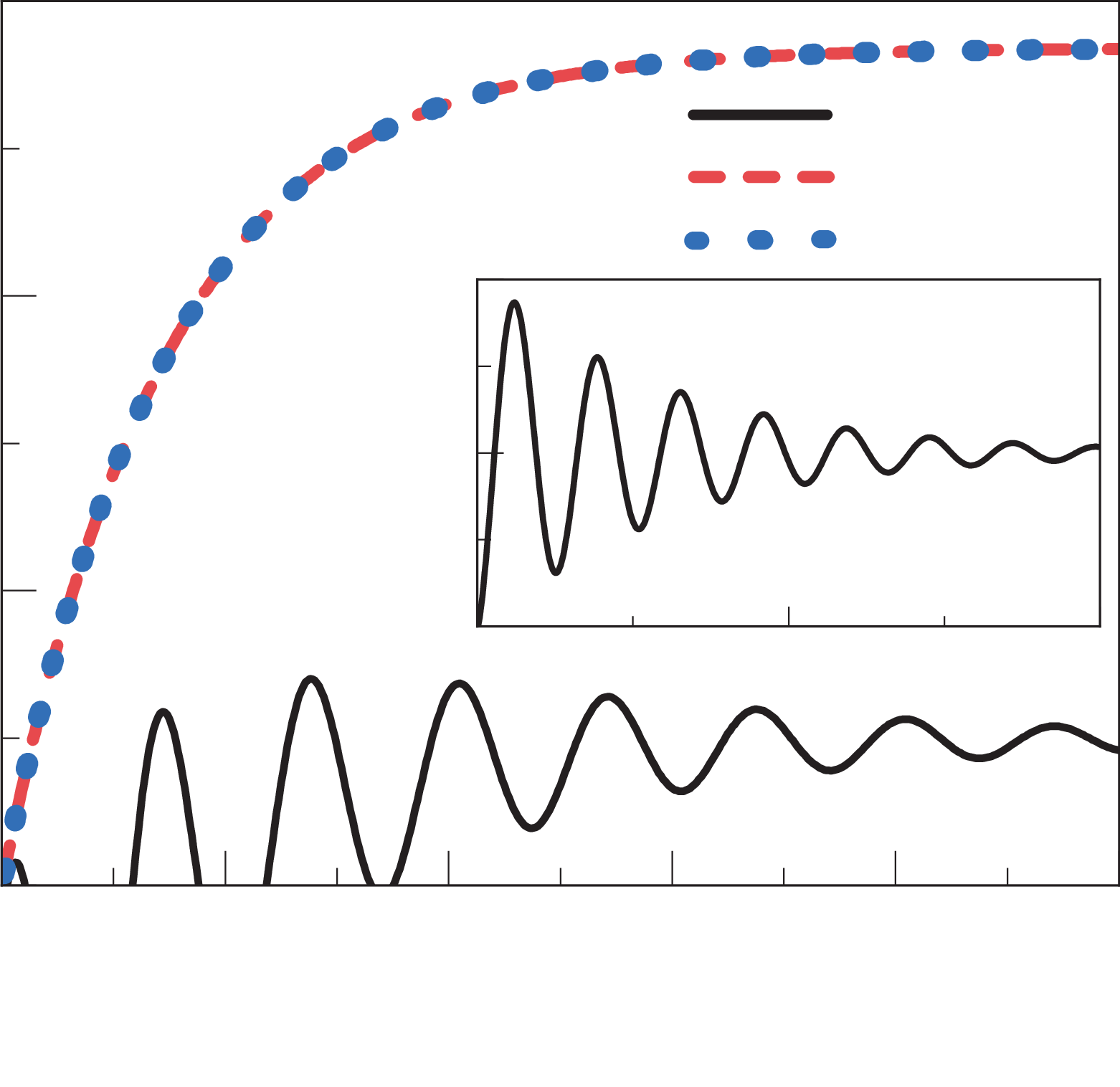}
 \put(-25,102){\scalebox{1.2}{(b)}}
 \put(-20,50){\rotatebox{90}
{\scalebox{1.2}{$-\langle \mathrm{w_{tot}}\rangle$}}}
 \put(25,47){\rotatebox{90}
{\scalebox{0.9}{$-\langle \mathrm{w_{coh}}\rangle$}}}
\put(-5,17){\scalebox{1.1}{$0$}}
\put(-10,42){\scalebox{1.1}{$0.2$}}
\put(-10,68.5){\scalebox{1.1}{$0.4$}}
\put(-10,94){\scalebox{1.1}{$0.6$}}
\put(30.5,40){\scalebox{0.8}{-0.25}}
\put(38.5,55){\scalebox{0.8}{0}}
\put(32.5,70){\scalebox{0.8}{0.25}}
\put(41.5,37){\scalebox{0.8}{0}}
\put(68,37){\scalebox{0.8}{2.5}}
\put(68,33){\scalebox{1.1}{$\tau_h$}}
\put(93,37){\scalebox{0.8}{5.0}}
\put(-2,12){\scalebox{1.1}{0}}
\put(16,12.5){\scalebox{1.1}{1.0}}
\put(36,12.5){\scalebox{1.1}{2.0}}
\put(56,12.5){\scalebox{1.1}{3.0}}
\put(76,12.5){\scalebox{1.1}{4.0}}
\put(95,12.5){\scalebox{1.1}{5.0}}
\put(46,5){\scalebox{1.4}{$\tau_h$}}
\put(78,74){\scalebox{0.95}{$S_{\mathcal{C}}$}}
\put(78,79.5){\scalebox{0.95}{$S_{\mathcal{B}}$}}
\put(78,85){\scalebox{0.95}{$S_{\mathcal{A}}$}}
 \end{overpic}
	\caption{
    (a) The cooling time $\tau_c$ as a function of the hot-stroke duration $\tau_h$ for engines operating with systems $S_{\mathcal{A}}$ (black solid  line), $S_{\mathcal{B}}$ (red dashed line), and $S_{\mathcal{C}}$ (blue dotted line). (b) Total extracted work, $-\langle\mathrm{w_{tot}}\rangle$, as a function of the hot-stroke duration $\tau_h$.  Inset: the coherence work $\langle\mathrm{w_{coh}}\rangle$ versus time $\tau_h$.  The parameters are $\gamma_c=\gamma_h=1$, $b_x(0)=0$, $b_x(\tau)=1,$ $b_z(0)=b_z(\tau)=3/\sqrt{2}$, $\beta_c=1$, $\beta_h=0.2$,  $\tau_{ch}=1.2$, $t^*=0.304$ and $t_p=0.456$.}
	\label{tch}
\end{figure}

By contrast, the suppression of residual nonadiabatic transitions and energy-basis coherence in the STA and EPS protocols yields a simpler expression:
\begin{align}
\langle q_h\rangle_{\mathcal{B},\mathcal{C}}
=&\left[\langle n(t_2)\rangle_{\mathcal{B},\mathcal{C}}
-\langle n(t_0)\rangle\right]\omega_h.
\label{qhCD}
\end{align}

The detailed derivations of Eqs. (\ref{wf})--(\ref{qhCD}) are provided in Appendix \ref{ana}. 

The output power is defined as the net work extracted per cycle time, $P=-\langle \mathrm{w}_{\mathrm{tot}}\rangle/\tau_{\mathrm{cyc}}.$
For the conventional and EPS-Otto engines, the output power is
\begin{align}
P_{\mathcal{A,C}}
=\frac{-\langle \mathrm{w}_{\mathrm{tot}}\rangle_{\mathcal{A,C}}}
{\tau_{\mathrm{cyc}}^{\mathcal{A,C}}},
\label{PA}
\end{align}

\begin{figure}
\begin{overpic}[width=5.5cm]{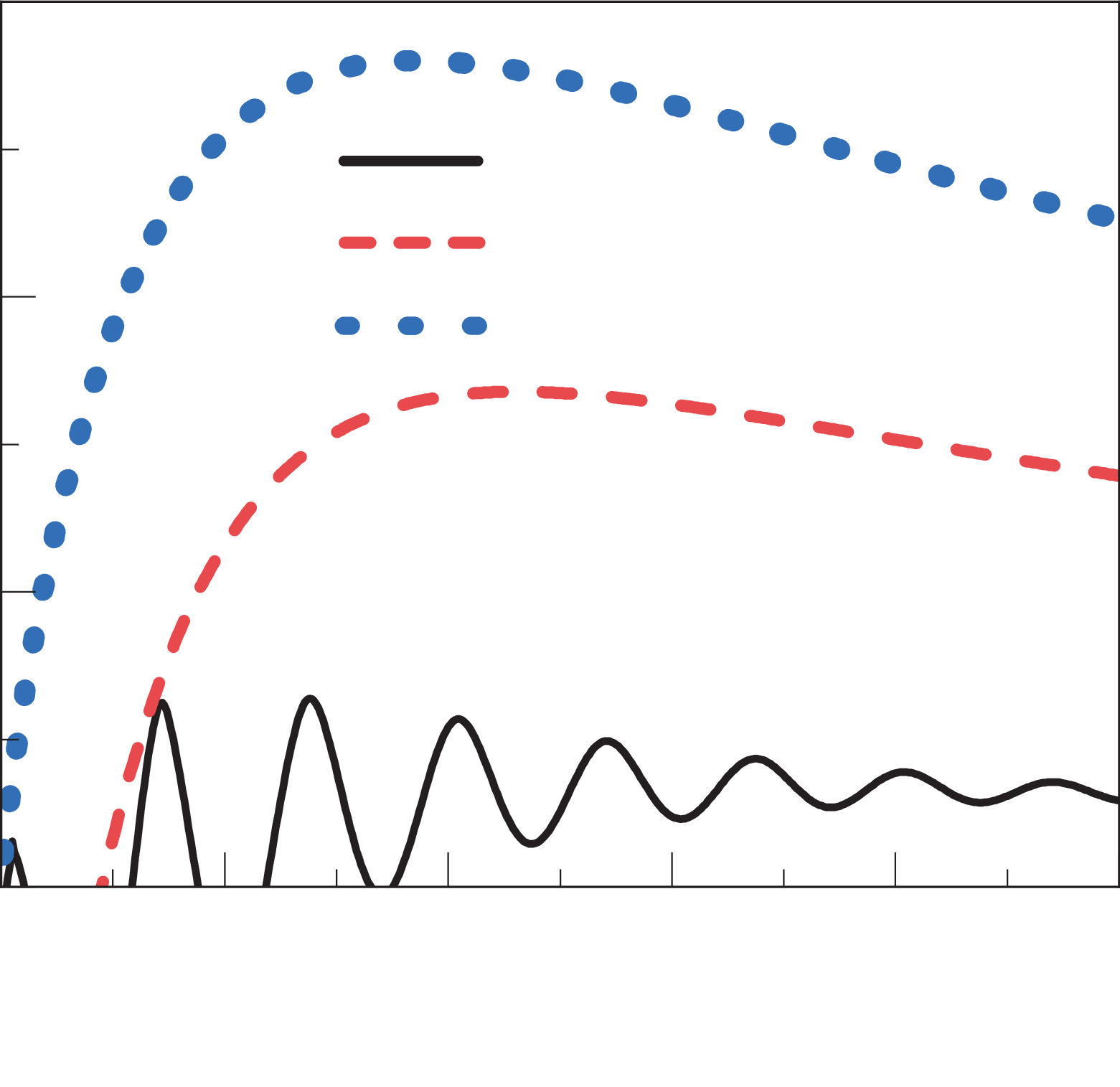}
  \put(-25,102){\scalebox{1.2}{(a)}}
\put(-24,54){\rotatebox{90}
{\scalebox{1.3}{$P$}}}
\put(-5,17){\scalebox{1.1}{$0$}}
\put(-13,42.5){\scalebox{1.1}{$0.02$}}
\put(-13,68.5){\scalebox{1.1}{$0.04$}}
\put(-13,94){\scalebox{1.1}{$0.06$}}
\put(-2,12){\scalebox{1.1}{0}}
\put(16,12.5){\scalebox{1.1}{1.0}}
\put(36,12.5){\scalebox{1.1}{2.0}}
\put(56,12.5){\scalebox{1.1}{3.0}}
\put(76,12.5){\scalebox{1.1}{4.0}}
\put(95,12.5){\scalebox{1.1}{5.0}}
\put(46,5){\scalebox{1.4}{$\tau_h$}}
\put(47,81.5){\scalebox{0.95}{$S_{\mathcal{A}}$}}
\put(47,73.5){\scalebox{0.95}{$S_{\mathcal{B}}$}}
\put(47,65.5){\scalebox{0.95}{$S_{\mathcal{C}}$}}
  \end{overpic} 
  \hspace{0.4in}
\begin{overpic}[width=5.5cm]{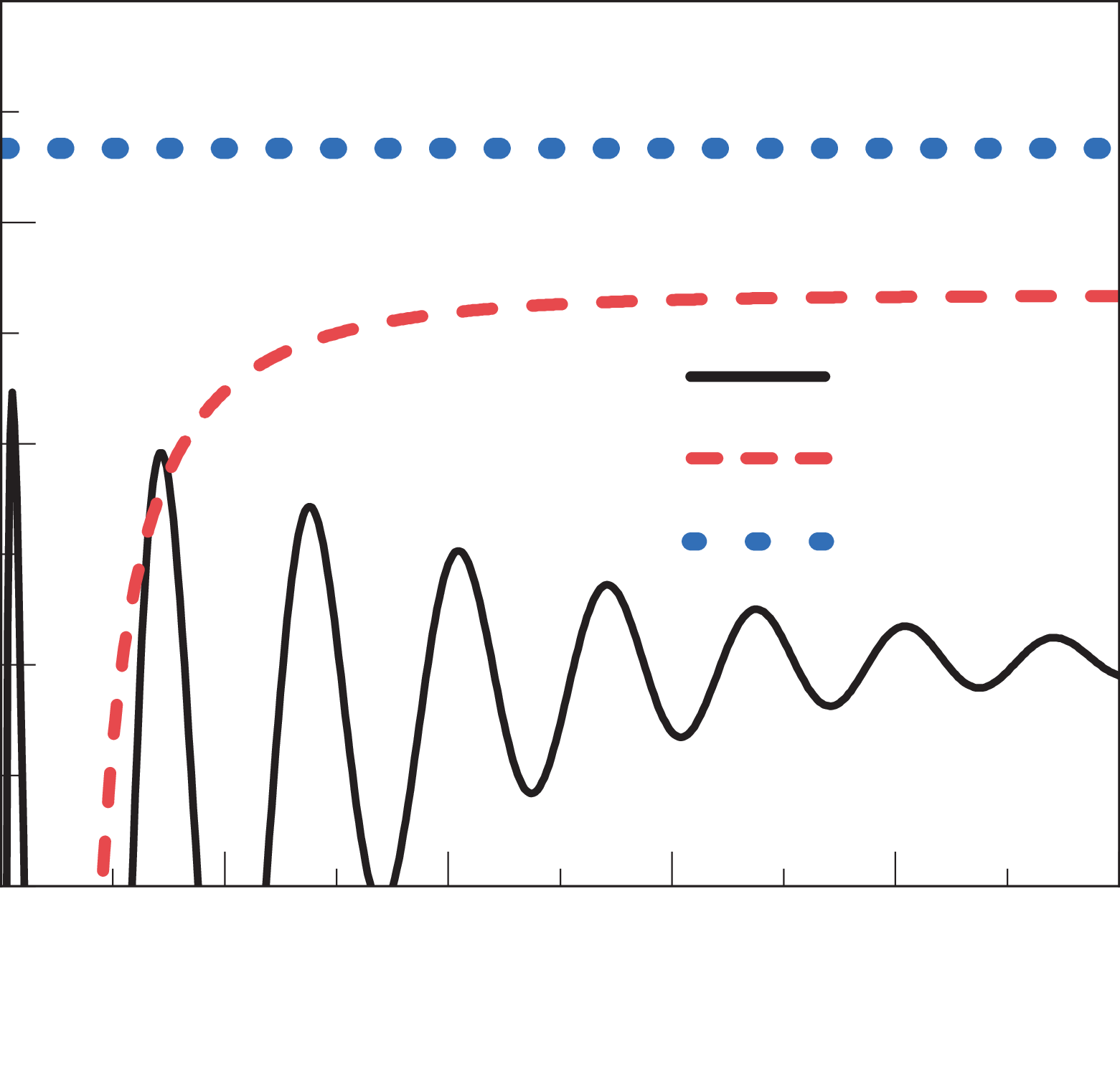}
 \put(-25,102){\scalebox{1.2}{(b)}}
\put(-25,54){\rotatebox{90}
{\scalebox{1.4}{$\eta$}}}
\put(-2,12){\scalebox{1.1}{0}}
\put(16,12.5){\scalebox{1.1}{1.0}}
\put(36,12.5){\scalebox{1.1}{2.0}}
\put(56,12.5){\scalebox{1.1}{3.0}}
\put(76,12.5){\scalebox{1.1}{4.0}}
\put(95,12.5){\scalebox{1.1}{5.0}}
\put(46,5){\scalebox{1.4}{$\tau_h$}}
\put(42,88){\scalebox{1.2}{$\eta_{\rm Otto}$}}
\put(-4,16){\scalebox{1.1}{0}}
\put(-10,36){\scalebox{1.1}{0.2}}
\put(-10,55.5){\scalebox{1.1}{0.4}}
\put(-10,75.2){\scalebox{1.1}{0.6}}
\put(-10,95){\scalebox{1.1}{0.8}}
\put(78,46.7){\scalebox{0.95}{$S_{\mathcal{C}}$}}
\put(78,54.4){\scalebox{0.95}{$S_{\mathcal{B}}$}}
\put(78,61.9){\scalebox{0.95}{$S_{\mathcal{A}}$}}
\end{overpic} 
  \caption{  Output power (a) and thermodynamic efficiency (b) as functions of the hot-stroke duration $\tau_h$. The parameters are the same as those in Fig.~\ref{tch}.}
  \label{peta}
\end{figure}

For the STA-Otto engine, counterdiabatic driving requires an auxiliary control Hamiltonian, whose energetic cost must be included in the performance assessment. Following Refs.~\cite{Abah18,Abah19a,Cak19}, the costs associated with the
two strokes are evaluated as
\begin{align}
P_{\mathcal{B}}
=\frac{-\langle \mathrm{w}_{\mathrm{tot}}\rangle_{\mathcal{B}}
-\langle\dot{H}_{\mathrm{CD}}\rangle}
{\tau_{\mathrm{cyc}}^{\mathcal{B}}},
\label{PB}
\end{align}
where
$\langle \dot{H}_{\mathrm{CD}}\rangle=\langle \dot{H}^{ch}_{\mathrm{CD}}\rangle+\langle \dot{H}^{hc}_{\mathrm{CD}}\rangle$
denotes the total energetic cost of counterdiabatic
driving during the compression and expansion strokes.
Following Ref.~\cite{Cak19}, the cost is evaluated as $\langle \dot{H}^{ch}_{\mathrm{CD}}\rangle
=\int_0^{\tau_{ch}}
\mathrm{Tr}[
\rho_0^{ch}(t)\dot{H}_{\mathrm{CD}}^{ch}(t)
]dt,$ $\langle \dot{H}^{hc}_{\mathrm{CD}}\rangle
=\int_0^{\tau_{hc}}
\mathrm{Tr}[
\rho_0^{hc}(t)\dot{H}_{\mathrm{CD}}^{hc}(t)
]dt$,
where $\rho_0^{ch}(t)$ and $\rho_0^{hc}(t)$
denote the reference states evolved under the corresponding
bare Hamiltonians without counterdiabatic driving.

The thermodynamic efficiency of the conventional Otto and EPS-Otto engines can be expressed in a unified form:
\begin{align}
\eta_{\mathcal{A},\mathcal{C}}
=1-\frac{\omega_c}{\omega_h}+\delta_{\mathcal{A},\mathcal{C}},
\label{etaAC}
\end{align}
where
\begin{align}
\delta_{\mathcal A}
=
\frac{\omega_c}{\omega_h}
\frac{
2\langle n(t_0)\rangle\zeta_{dr}
+\langle n(t_2)\rangle_{\mathcal A}
-\langle n(t_3)\rangle_{\mathcal A}
}{
2\langle n(t_0)\rangle\zeta_{dr}
+\langle n(t_2)\rangle_{\mathcal A}
-\langle n(t_0)\rangle
},
\qquad
\delta_{\mathcal C}=0.
\end{align}

In the quasistatic limit, $\zeta_{dr}\to0$ and $\langle n(t_3)\rangle_{\mathcal A}\to\langle n(t_2)\rangle_{\mathcal A}$, yielding $\delta_{\mathcal A}\to0$ and recovering the standard Otto efficiency. For EPS, destructive interference restores the initial populations and eliminates residual energy-basis coherence for an initially Gibbs state. Thus, $\delta_{\mathcal C}=0$ and $\eta_{\mathcal C}=\eta_{\rm Otto}=1-\omega_c/\omega_h$.

For the STA-Otto protocol, the energetic cost of counterdiabatic driving is included in both the useful output and the total energy input~\cite{Abah18,Abah19a,Cak19}. The corresponding efficiency is
\begin{align}
\eta_{\mathcal B}
=\frac{-\langle \mathrm{w}_{\mathrm{tot}}\rangle_{\mathcal B}}
{\langle q_h\rangle_{\mathcal B}+\langle \dot{H}_{\mathrm{CD}}\rangle}.
\label{etaB}
\end{align}

The STA-Otto and EPS-Otto protocols thus suppress nonadiabatic effects through distinct mechanisms. While STA requires an auxiliary control Hamiltonian and incurs an additional energetic cost, EPS achieves population restoration without auxiliary control fields, at the expense of the additional pause duration in the unitary strokes.

\begin{figure*}
 \begin{overpic}[width=4.5cm]{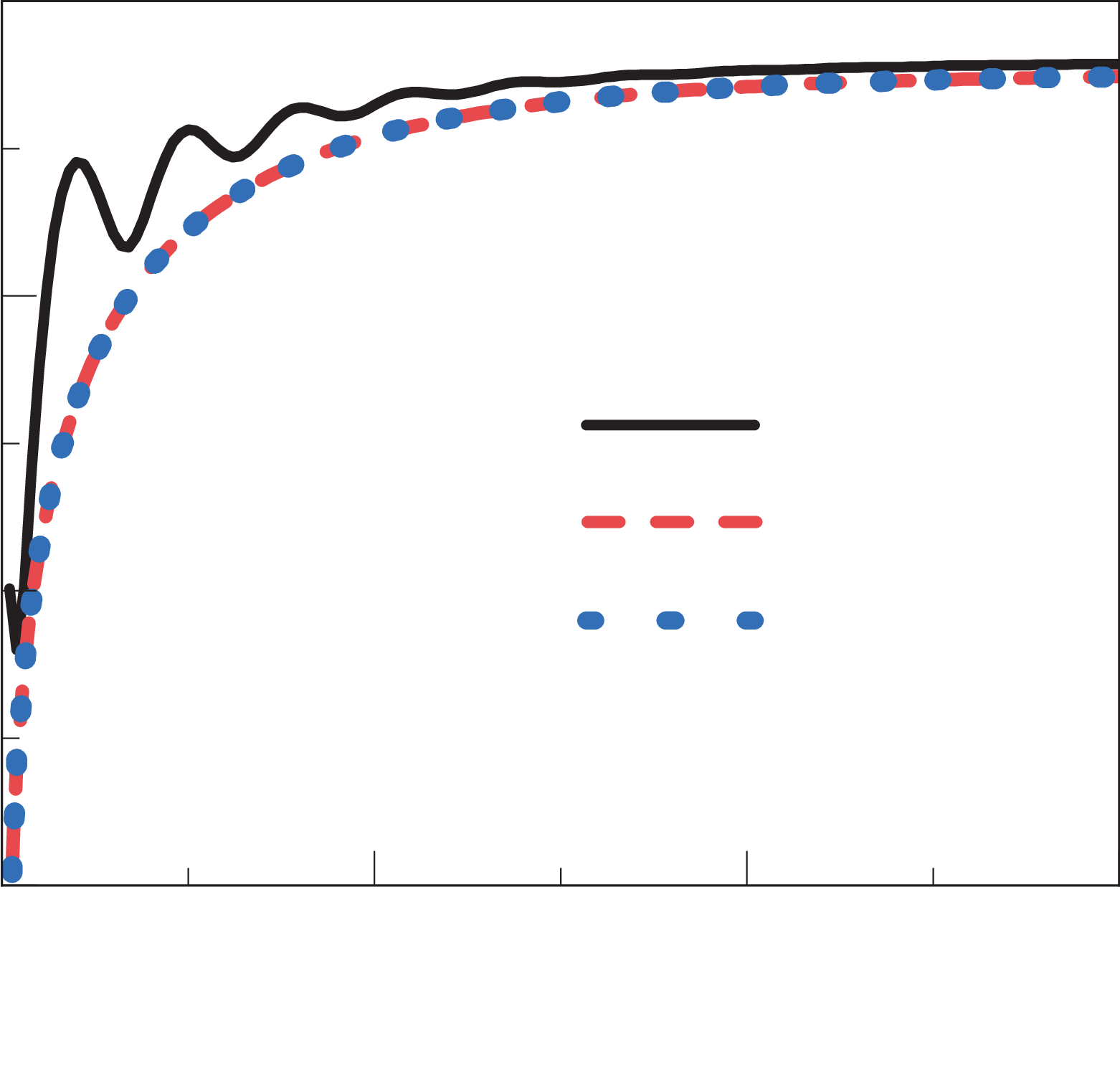}
 \put(-25,102){\scalebox{1.2}{(a)}}
 \put(-20,50){\rotatebox{90}
{\scalebox{1.4}{$\tau_c$}}}
\put(-5,17){\scalebox{1.1}{$5$}}
\put(-5,42){\scalebox{1.1}{$9$}}
\put(-8.5,68.5){\scalebox{1.1}{$13$}}
\put(-8.5,94){\scalebox{1.1}{$17$}}
\put(-2,11){\scalebox{1.1}{0}}
\put(31.5,11){\scalebox{1.1}{5}}
\put(62.5,11){\scalebox{1.1}{10}}
\put(93.5,11){\scalebox{1.1}{15}}
\put(46,5){\scalebox{1.4}{$\tau_h$}}
\put(72,39.5){\scalebox{0.95}{$S_{\mathcal{C}}$}}
\put(72,48.3){\scalebox{0.95}{$S_{\mathcal{B}}$}}
\put(72,57.5){\scalebox{0.95}{$S_{\mathcal{A}}$}}
 \end{overpic}
  \hspace{0.6in}
  \begin{overpic}[width=4.5cm]{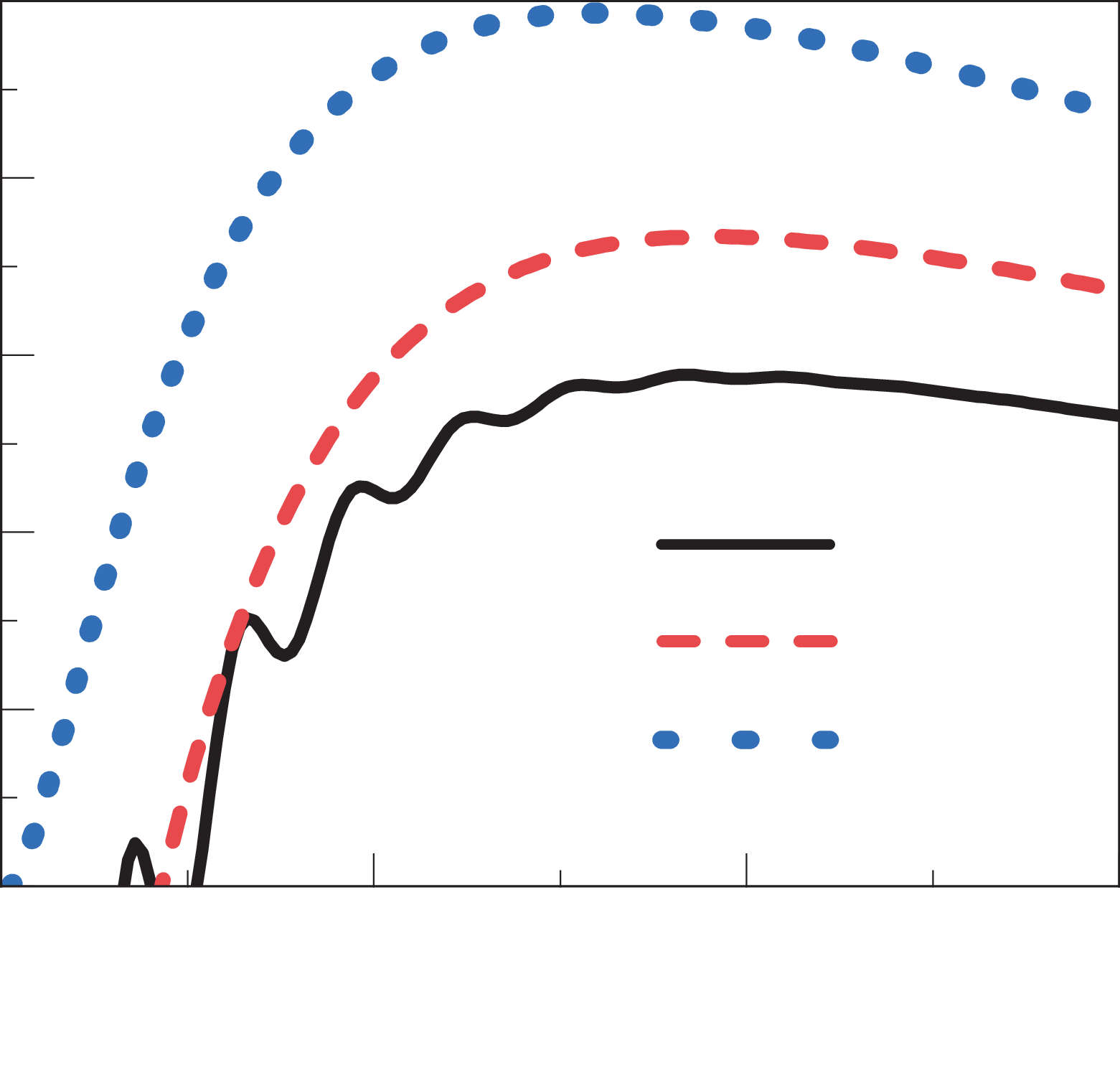}
\put(-29,102){\scalebox{1.2}{(b)}}
\put(-30,55){\rotatebox{90}
{\scalebox{1.4}{$P$}}}
\put(-5,17){\scalebox{1.1}{$0$}}
\put(-20,31.5){\scalebox{1.1}{$0.002$}}
\put(-20,47){\scalebox{1.1}{$0.004$}}
\put(-20,63){\scalebox{1.1}{$0.006$}}
\put(-20,79){\scalebox{1.1}{$0.008$}}
\put(-20,94){\scalebox{1.1}{$0.010$}}
\put(-2,11){\scalebox{1.1}{0}}
\put(31.5,11){\scalebox{1.1}{5}}
\put(62.5,11){\scalebox{1.1}{10}}
\put(93.5,11){\scalebox{1.1}{15}}
\put(46,5){\scalebox{1.4}{$\tau_h$}}
\put(79,29){\scalebox{0.95}{$S_{\mathcal{C}}$}}
\put(79,38){\scalebox{0.95}{$S_{\mathcal{B}}$}}
\put(79,46.5){\scalebox{0.95}{$S_{\mathcal{A}}$}}
 \end{overpic}
 \hspace{0.55in}
  \begin{overpic}[width=4.5cm]{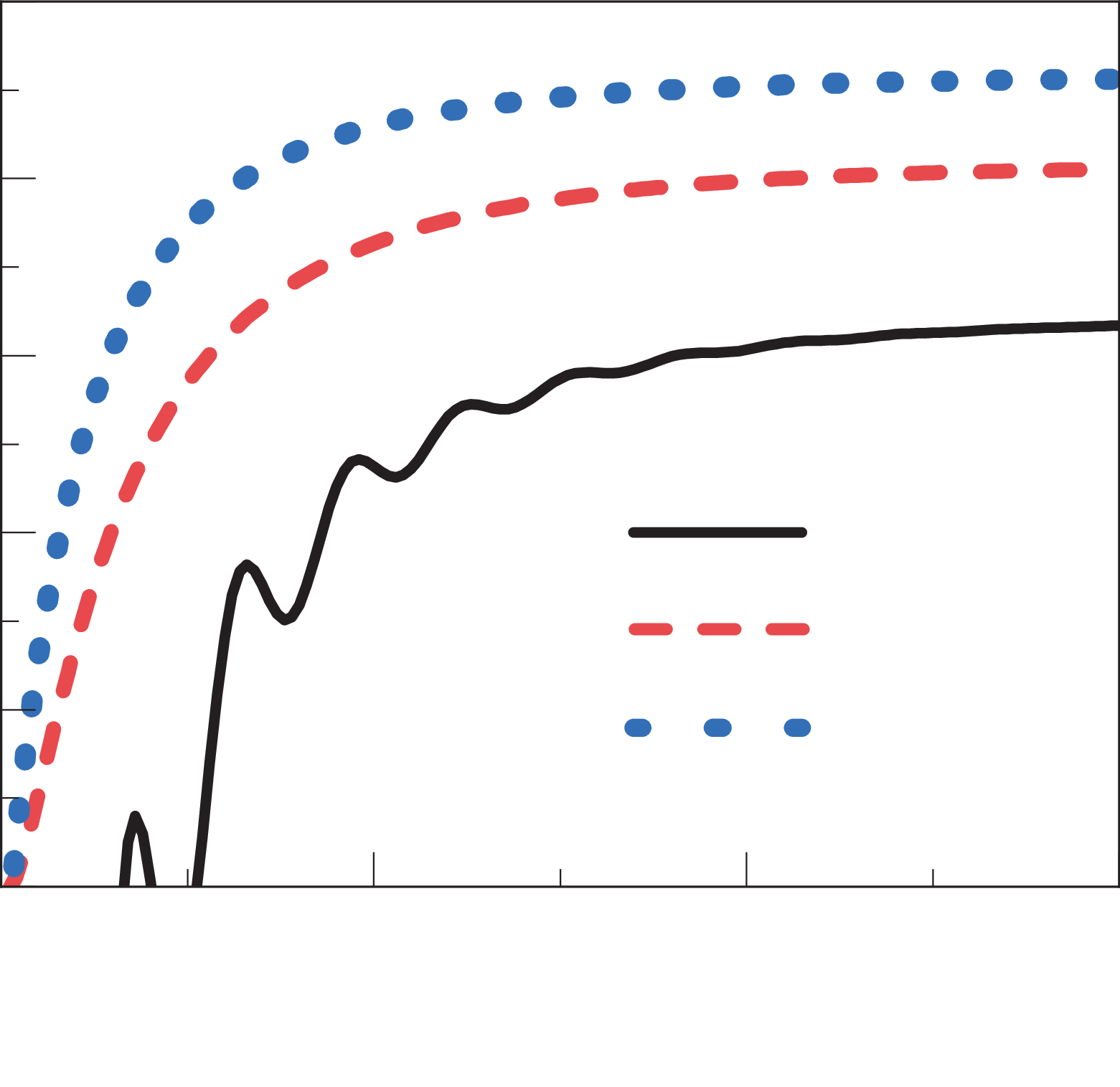}
\put(-25,102){\scalebox{1.2}{(c)}}
\put(-21,55){\rotatebox{90}
{\scalebox{1.4}{$\eta$}}}
\put(-5,17){\scalebox{1.1}{$0$}}
\put(-11,31.5){\scalebox{1.1}{$0.1$}}
\put(-11,47.5){\scalebox{1.1}{$0.2$}}
\put(-11,63){\scalebox{1.1}{$0.3$}}
\put(-11,79){\scalebox{1.1}{$0.4$}}
\put(-11,94){\scalebox{1.1}{$0.5$}}
\put(-2,11){\scalebox{1.1}{0}}
\put(31.5,11){\scalebox{1.1}{5}}
\put(62.5,11){\scalebox{1.1}{10}}
\put(93.5,11){\scalebox{1.1}{15}}
\put(46,5){\scalebox{1.4}{$\tau_h$}}
\put(77,30){\scalebox{0.95}{$S_{\mathcal{C}}$}}
\put(77,39){\scalebox{0.95}{$S_{\mathcal{B}}$}}
\put(77,47.5){\scalebox{0.95}{$S_{\mathcal{A}}$}}
 \end{overpic}
\caption{The cold-stroke duration $\tau_c$ (a), output power $P$ (b), and efficiency $\eta$ (c) as functions of the hot-stroke duration $\tau_h$. The black solid, red dashed, and blue dotted curves correspond to schemes $S_\mathcal{A}$, $S_\mathcal{B}$, and $S_\mathcal{C}$, respectively. The other parameters are the same as those used in Fig.~\ref{tch}, whereas the two-qubit model parameters are $J=0.7$, $t^*=0.389$, and $t_p=1.037$.}
\label{two}
\end{figure*}
\subsection{Numerical analysis}\label{num}

We now compare the thermodynamic performance of the three quantum Otto protocols, denoted by $S_\mathcal{A}$, $S_\mathcal{B}$, and $S_\mathcal{C}$, corresponding to the conventional Otto engine, the STA-Otto engine, and the EPS-Otto engine, respectively.

Figure \ref{tch}(a) shows the cooling time $\tau_c$ as a function of the hot isochoric duration $\tau_h$. For $S_\mathcal{A}$, $\tau_c$ exhibits pronounced oscillations at short $\tau_h$, whose amplitude gradually decreases as $\tau_h$ increases. This behavior originates from the interference between the residual coherence after the hot isochoric stroke and the coherence generated by nonadiabatic transitions during the subsequent expansion stroke \cite{Pat19}. As $\tau_h$ increases, thermalization progressively suppresses the residual coherence, thereby weakening the interference and damping the oscillations.

By contrast, $S_\mathcal{B}$ and $S_\mathcal{C}$ exhibit smooth and completely overlapping curves. Their cooling times increase rapidly before approaching the same saturation value. This overlap arises because both protocols produce the same density matrix at the beginning of the cold isochoric stroke under the present model and parameters, owing to the perfect population recovery and suppression of energy-basis coherence at the end of the unitary strokes.
The cooling times of $S_\mathcal{B}$ and $S_\mathcal{C}$ are substantially shorter than that of $S_\mathcal{A}$, indicating accelerated thermal relaxation. This behavior may be related to the quantum Mpemba mechanism, in which the overlap of the initial state with slowly decaying Liouvillian modes plays an important role in determining the relaxation timescale \cite{Mor24,Zha26}. In the present case, counterdiabatic driving prevents coherence generation throughout the unitary strokes, whereas EPS eliminates residual energy-basis coherence at the end of the unitary strokes through destructive interference. Both mechanisms suppress coherence contributions to the subsequent thermal relaxation. Consequently, the initial states have reduced overlap with slowly decaying relaxation modes, leading to shorter cooling times.

Figure \ref{tch}(b) presents the total extracted work as a function of $\tau_h$. For $S_\mathcal{A}$, the extracted work exhibits pronounced damped oscillations, which gradually disappear as $\tau_h$ increases. These oscillations are closely associated with the coherence contribution to the work, as confirmed by the inset of Fig. \ref{tch}(b), where $\langle \mathrm{w}_{\mathrm{coh}}\rangle$ displays a similar oscillatory decay.
In contrast, $S_\mathcal{B}$ and $S_\mathcal{C}$ yield identical work outputs, as shown in Eq. (\ref{wbc}). Their extracted work increases rapidly with $\tau_h$ before saturating at a substantially higher value than that of $S_\mathcal{A}$. This enhancement results from the elimination of nonadiabatic transitions and coherence contributions in both protocols.

We next examine the output power and efficiency of the three protocols. Figure \ref{peta} compares their output powers, showing that $S_\mathcal{C}$ achieves the highest power, followed by $S_\mathcal{B}$ and $S_\mathcal{A}$. The improvement from $S_\mathcal{A}$ to $S_\mathcal{B}$ results from the suppression of nonadiabatic work losses, including the internal-friction and coherence contributions, together with a shorter cold isochoric relaxation time. These advantages outweigh the additional energetic cost of counterdiabatic driving. A further improvement is achieved by $S_\mathcal{C}$, which suppresses nonadiabatic work losses through destructive interference without auxiliary control fields. Although EPS introduces an additional pause duration $t_p$, the resulting reduction in work losses and the absence of an auxiliary control cost lead to higher output power. As $\tau_h$ increases, the output power initially rises with increasing heat absorption and work extraction. Once the working medium approaches thermal equilibrium with the hot bath, further increases in $\tau_h$ yield diminishing gains in extracted work while prolonging the cycle, resulting in a gradual decline in power.

A notable feature of $S_\mathcal{C}$ is that its efficiency reaches the standard Otto value $\eta_\mathcal{C}=1-\omega_c/\omega_h$ and remains unchanged with $\tau_h$, as shown in Fig. \ref{peta}(b). This behavior follows from the destructive-interference condition, which restores the initial energy populations and eliminates residual energy-basis coherence at the end of the unitary strokes. In contrast, $S_\mathcal{B}$ preserves the populations in the instantaneous energy eigenbasis throughout the unitary strokes by counterdiabatic driving, whereas $S_\mathcal{C}$ restores the initial populations only at the end of each unitary stroke by destructive interference. The additional energetic cost of counterdiabatic driving lowers the efficiency of $S_\mathcal{B}$ below the standard Otto value [see Eq. (\ref{etaB})]. The conventional protocol $S_\mathcal{A}$, on the other hand, is affected by finite-time nonadiabatic transitions and coherence contributions, resulting in a lower and oscillatory efficiency. These results demonstrate that EPS preserves the standard Otto efficiency while achieving higher output power.

\section{TWO-QUBIT HEAT ENGINE}\label{two1}

To examine the applicability of the proposed control protocols to interacting working media, we consider a two-qubit model described by \cite{Pic22,Wil24,Saj25,Cak19}
\begin{equation}
 H_0(t)=J\sigma_z^{(1)}\sigma_z^{(2)}
 +h(t)\left(\sigma_x^{(1)}+\sigma_x^{(2)}\right),
 \label{TH}
\end{equation}
where $J>0$ denotes the Ising coupling strength and $h(t)$ is the time-dependent transverse field, given by $h(t)=0.2+0.8[3(t/\tau)^2-2(t/\tau)^3]$. The instantaneous eigenvalues of the Hamiltonian in Eq. (\ref{TH}) are
$\varepsilon_1=-R(t)$, $\varepsilon_2=-J$,
$\varepsilon_3=J$, and $\varepsilon_4=R(t)$,
with the corresponding eigenstates given by
\begin{equation}
\begin{aligned}
|E_1(t)\rangle &=
-\sin\frac{\varphi(t)}{2}|\Phi^+\rangle
+\cos\frac{\varphi(t)}{2}|\Psi^+\rangle,\\
|E_2\rangle &=|\Psi^-\rangle,\qquad
|E_3\rangle=|\Phi^-\rangle,\\
|E_4(t)\rangle &=
\cos\frac{\varphi(t)}{2}|\Phi^+\rangle
+\sin\frac{\varphi(t)}{2}|\Psi^+\rangle,
\end{aligned}
\label{eigenstates}
\end{equation}
where $R(t)=\sqrt{J^2+4h^2(t)}$ and $\varphi(t)=\arctan[2h(t)/J].$
Here, $|\Phi^\pm\rangle=(|00\rangle\pm|11\rangle)/\sqrt{2}$
and $|\Psi^\pm\rangle=(|01\rangle\pm|10\rangle)/\sqrt{2}$
denote the Bell states. The driving Hamiltonian couples only $|\Phi^+\rangle$ and $|\Psi^+\rangle$, while $|\Phi^-\rangle$ and $|\Psi^-\rangle$ remain invariant. Thus, the nonadiabatic dynamics are confined to the two-dimensional subspace spanned by $|\Phi^+\rangle$ and $|\Psi^+\rangle$.  Consequently, the interference condition established in Sec.~\ref{pre} remains applicable to the coupled eigenstates $|E_1(t)\rangle$ and $|E_4(t)\rangle$, while the other two eigenstates remain unaffected by the unitary driving.

For the STA protocol, the counterdiabatic Hamiltonian is obtained as \cite{Cak19,Tak13}
\begin{equation}
H_{\mathrm{CD}}(t)=
\frac{J\dot{h}(t)}{2[J^2+4h^2(t)]}
\left(
\sigma_y^{(1)}\otimes\sigma_z^{(2)}
+
\sigma_z^{(1)}\otimes\sigma_y^{(2)}
\right),
\label{HCD}
\end{equation}
where $\dot{h}(t)=4.8(t/\tau^2)(1-t/\tau)$.

During the isochoric strokes, we restrict the dissipative dynamics to transitions between adjacent energy levels by setting $\Gamma_{ij}=0$ for $|i-j|>1$. Accordingly, the Lindblad operators connect neighboring instantaneous energy eigenstates, while direct transitions between nonadjacent levels are neglected \cite{Sch01,Xia23,Liu24}. The work output, heat absorption, cycle duration, and efficiency are evaluated using the same thermodynamic definitions as in the single-qubit model.

We now compare the performance of the two-qubit Otto engine under the three protocols, $S_\mathcal{A}$, $S_\mathcal{B}$, and $S_\mathcal{C}$. Figure \ref{two} shows the cold-stroke duration $\tau_c$, output power $P$, and efficiency $\eta$ as functions of the hot-stroke duration $\tau_h$.

As shown in Fig. \ref{two}(a), the conventional protocol $S_\mathcal{A}$ exhibits pronounced damped oscillations at short $\tau_h$. These oscillations originate from the residual energy-basis coherence generated during the finite-time unitary strokes. Since the nonadiabatic dynamics of the two-qubit model are confined to an effective two-level subspace, the same coherence-induced mechanism identified in the single-qubit engine also governs its relaxation dynamics [see Fig. \ref{tch}(a)]. By contrast, $S_\mathcal{B}$ and $S_\mathcal{C}$ suppress residual energy-basis coherence through different mechanisms. In $S_\mathcal{B}$, counterdiabatic driving maintains transitionless evolution throughout the unitary strokes. In $S_\mathcal{C}$, destructive interference between transition amplitudes eliminates the residual nonadiabatic transition at the end of each unitary stroke. Both protocols therefore prepare states without energy-basis coherence before the cold isochoric stroke. This reduces their overlap with slowly decaying relaxation modes, leading to shorter cooling times and suppressing the oscillations observed in $S_\mathcal{A}$.

Figure \ref{two}(b) shows that the output power depends nonmonotonically on $\tau_h$, reaching a maximum at an intermediate duration. This behavior reflects the competition between increased heat absorption and the accompanying increase in cycle duration. Both $S_\mathcal{B}$ and $S_\mathcal{C}$ yield higher output power than $S_\mathcal{A}$, owing to the suppression of nonadiabatic and coherence-related work contributions, together with shorter cooling times. Although both controlled protocols improve the extracted work, $S_\mathcal{B}$ incurs an additional energetic cost from counterdiabatic driving. In contrast, $S_\mathcal{C}$ achieves transition suppression through destructive interference without auxiliary control fields. Despite the additional pause duration, this allows $S_\mathcal{C}$ to retain a larger net output power.

As shown in Fig. \ref{two}(c), the efficiency increases with $\tau_h$ and gradually approaches a saturation value. Both controlled protocols outperform the conventional scheme because they suppress nonadiabatic transitions and residual coherence. However, the counterdiabatic control cost further reduces the efficiency of $S_\mathcal{B}$. The EPS protocol avoids this additional cost while maintaining the suppression of residual transitions, allowing $S_\mathcal{C}$ to achieve the highest efficiency in the considered parameter regime. These results demonstrate that the interference-based EPS protocol can improve both output power and efficiency in an interacting two-qubit working medium.\section{Discussion and conclusions} \label{dis}

In this work, we have investigated the EPS protocol for perfect population recovery in finite-time quantum Otto engines. Unlike counterdiabatic driving, which suppresses nonadiabatic transitions throughout the driving process by introducing an auxiliary control Hamiltonian, EPS achieves population recovery through destructive interference between transition amplitudes generated during two nonadiabatic stages. This mechanism allows the working medium to undergo nonadiabatic evolution during the intermediate stages while suppressing residual transitions at the end of the stroke.

For the single-qubit engine, we have derived analytical expressions for the work output, heat input, and efficiency under conventional, STA, and EPS protocols. Both STA and EPS eliminate the net contributions of nonadiabatic transitions and energy-basis coherences to the work output. Their costs, however, differ: STA requires additional energy to implement the counterdiabatic driving, whereas EPS requires only an additional pause duration without introducing an auxiliary control field. Consequently, EPS recovers the standard Otto efficiency and achieves higher output power than both conventional and STA protocols in the considered parameter regime, even when the additional pause time is included.

We have further extended the analysis to an interacting two-qubit model. The driving Hamiltonian couples only an effective two-level subspace, allowing the interference condition established for the single-qubit system to be applied to the coupled eigenstates. The two-qubit results show that EPS also achieves higher output power and efficiency than the conventional and STA protocols in the considered parameter regime. As in the single-qubit case, its control cost is associated with the additional pause time rather than the energetic cost of an auxiliary counterdiabatic field.
These results establish interference engineering as an alternative approach to suppressing nonadiabatic effects in finite-time quantum heat engines. Future work may further investigate the robustness of EPS against environmental noise.

\begin{acknowledgements}
This work was supported by the National Natural Science Foundation of China under Grant No. 12465009. The authors also acknowledge funding from the Major Program of the Jiangxi
Provincial Natural Science Foundation under Grant No.
20224ACB201007.
	\end{acknowledgements}

\appendix

\section{Detailed derivation of the EPS protocol}
\label{appEPS}

In this appendix, we derive the conditions for perfect population recovery under the EPS protocol using the density matrix formalism. The protocol consists of two nonadiabatic driving stages separated by an intermediate pause. By analyzing the resulting transition amplitudes, we obtain the conditions that determine the pause position and duration.

We consider a two-level working medium governed by the time-dependent Hamiltonian
\begin{equation}
H_0(t)=\frac{\pi}{2}
\left[
b_z(t)\sigma_z
+b_x(t)\sigma_x
\right],
\end{equation}
where $b_z(t)=1+\left(\frac{3}{\sqrt{2}}-1\right)\kappa(t)$, $b_x(t)=\frac{3}{\sqrt{2}}\kappa(t)$, and $\kappa(t)=3(t/\tau)^2-2(t/\tau)^3$. We define the instantaneous energy gap as
$\omega(t)=\pi\sqrt{b_z^2(t)+b_x^2(t)}$.

The initial state is a Gibbs state $\rho_i=\mathrm{diag}(p_+,p_-)$ in the instantaneous energy eigenbasis. We divide the evolution into two nonadiabatic driving stages separated by a pause at $t=t^*$.
The propagators for the two driving stages are expressed in the instantaneous energy basis as $U_1=(u_{ij})_{i,j=1}^{2}$ and $U_2=(v_{ij})_{i,j=1}^{2}$, respectively, while the intermediate pause is described by $U_P=\mathrm{diag}(e^{-i\omega^*t_p/2},e^{i\omega^*t_p/2})$, where $\omega^*=\omega(t^*)$.
The total evolution operator is $U_{\mathrm{EPS}}=U_2U_PU_1$, and the final state is $\rho_f=U_{\mathrm{EPS}}\rho_iU_{\mathrm{EPS}}^\dagger$.
Since an overall phase does not affect the density matrix, the total propagator can be parametrized as
\begin{equation}
U_{\mathrm{EPS}}=
\begin{pmatrix}
q&-c^*\\
c&q^*
\end{pmatrix},
\end{equation}
where $q=v_{11}u_{11}e^{-i\omega^*t_p/2}
+v_{12}u_{21}e^{i\omega^*t_p/2}$ and $c=v_{21}u_{11}e^{-i\omega^*t_p/2}
+v_{22}u_{21}e^{i\omega^*t_p/2}.$
Here, $|q|^2+|c|^2=1$ follows from unitarity.
Consequently, the final density matrix takes the form
\begin{equation}
\rho_f=
\begin{pmatrix}
p_+|q|^2+p_-|c|^2
&
c^*(p_+q-p_-q^*)
\\
c(p_+q^*-p_-q)
&
p_+|c|^2+p_-|q|^2
\end{pmatrix}.
\end{equation}

To achieve perfect population recovery, the transition probability between the two instantaneous energy eigenstates must vanish, which requires $c=0$. In particular, the final population of the lower energy eigenstate is
$\rho_{f,22}=p_-+(p_+-p_-)|c|^2$.
For a nondegenerate Gibbs state at finite temperature, $p_+\neq p_-$, and hence $\rho_{f,22}=p_-$ if and only if $c=0$. By unitarity, this condition also ensures that the other energy-level population is recovered.

Substituting the expression for $c$ into the condition $c=0$ yields
\begin{equation}
v_{21}u_{11}e^{-i\omega^*t_p/2}
=-v_{22}u_{21}e^{i\omega^*t_p/2}.
\label{eq:A7}
\end{equation}

Taking the modulus of both sides gives
$|v_{21}||u_{11}|=|v_{22}||u_{21}|$.
Introducing the transition probabilities of the two nonadiabatic stages as $\xi_1=|u_{21}|^2$ and $\xi_2=|v_{21}|^2$, and using the unitarity of $U_1$ and $U_2$, we obtain $\xi_2(1-\xi_1)=(1-\xi_2)\xi_1$,
which leads to the amplitude-matching condition
\begin{equation}
    \xi_1=\xi_2.
    \label{eq:A8}
\end{equation}

Equation (\ref{eq:A8}) determines the pause position $t^*$ by requiring equal transition probabilities in the two nonadiabatic stages.

Once the amplitude-matching condition is satisfied, Eq.~(\ref{eq:A7}) reduces to the phase-matching condition
\begin{equation}
e^{i\omega^*t_p}
=-\frac{v_{21}u_{11}}{v_{22}u_{21}}.
\label{eq:A9}
\end{equation}

Taking the argument of both sides gives the required pause duration,
\begin{equation}
t_p=
\frac{1}{\omega^*}
\left[
\arg\left(-\frac{v_{21}u_{11}}{v_{22}u_{21}}\right)
+2n\pi
\right],
\qquad n\in\mathbb{Z}.
\label{eq:A10}
\end{equation}

The expression in Eq.~(\ref{tp}) applies when $v_{22}u_{21}\neq0$. When this condition is not satisfied, the phase-matching condition should be evaluated directly from Eq.~(\ref{eq:A7}). The integer $n$ is chosen such that $t_p\geq0$, and the smallest nonnegative solution is selected to minimize the additional driving time.

Equations~(\ref{eq:A8}) and~(\ref{eq:A10}) thus provide the two conditions required for perfect population recovery. The former determines the pause position by matching the transition probabilities of the two driving stages, whereas the latter determines the pause duration by enforcing destructive interference between the corresponding transition amplitudes. In practice, the propagators $U_1$ and $U_2$ are calculated numerically as functions of $t^*$, and the two conditions are solved sequentially to obtain $t^*$ and $t_p$. The same procedure applies to the reverse driving stroke.

\section{Analytical derivation of the energy transferred in each stroke}\label{ana}

In this Appendix, we derive the analytical expressions for the work output and heat input of the quantum Otto cycle. We consider the internal energy at the four corners of the cycle, including the contributions from nonadiabatic transitions and quantum coherence.

Initially, at time $t_0=0$, the system is in the Gibbs state $\rho(t_0)=\rho_c^{eq}$, with Hamiltonian $H_c=\omega_c\sigma_z/2$. The initial internal energy is $E(t_0)=\mathrm{Tr}[\rho(t_0)H_c]=\langle n(t_0)\rangle\omega_c$, where $\langle n(t_0)\rangle=[\langle e(t_0)|\rho_c^{eq}|e(t_0)\rangle-\langle g(t_0)|\rho_c^{eq}|g(t_0)\rangle]/2$, and $|e(t_0)\rangle$ and $|g(t_0)\rangle$ represent the excited and ground states in the $\sigma_z$ basis.

During the unitary compression from $t_0$ to $t_1$, the Hamiltonian changes from $H_c$ to $H_h=\omega_h(\sigma_z+\sigma_x)/(2\sqrt{2})$. The density matrix evolves according to $\rho(t_1)=U_{ch}\rho(t_0)U_{ch}^{\dagger}$. The internal energy at the end of this stroke is \cite{Pat19}
\begin{equation}
\begin{aligned}
E(t_1)
&=\mathrm{Tr}[\rho(t_1)H_h]=\sum_{nn'}(\rho_c^{eq})^{nn'}
\sum_m\varepsilon_h^m U_{ch}^{mn}(U_{ch}^{mn'})^\dagger\\
&=\langle n(t_0)\rangle(1-2\zeta_{dr})\omega_h.
\end{aligned}
\label{eb3}
\end{equation}
where $\zeta_{dr}$ quantifies the nonadiabatic transition probability during the finite-time unitary stroke \cite{Ass19}. It is given by
$\zeta_{dr}=|\langle e(t_1)|U_{ch}|g(t_0)\rangle|^2
=|\langle e(t_3)|U_{hc}|g(t_2)\rangle|^2$.
The two expressions are equal because the compression and expansion strokes use the corresponding forward and reverse driving protocols. For a two-level unitary evolution, the transition probabilities between the two energy levels are equal in the two directions.

Since no heat is exchanged during the compression stroke, the average work is determined by the internal energy difference:
\begin{equation}
\begin{aligned}
\langle\mathrm{w}_{ch}\rangle
=E(t_1)-E(t_0)
=\langle n(t_0)\rangle
[\omega_h(1-2\zeta_{dr})-\omega_c].
\end{aligned}
\label{eb5}
\end{equation}

After compression, the system is coupled to the hot reservoir at inverse temperature $\beta_h$, while the Hamiltonian remains fixed at $H_h$. The density matrix evolves toward the thermal state $\rho_h^{eq}=e^{-\beta_hH_h}/Z_h$, where $Z_h=\mathrm{Tr}[e^{-\beta_hH_h}]$. At the end of this hot isochoric stroke, the internal energy is
\begin{equation}
E(t_2)=\mathrm{Tr}[\rho(t_2)H_h]
=\langle n(t_2)\rangle\omega_h.
\label{eb6}
\end{equation}
where  $\langle n(t_2)\rangle=[\langle e(t_2)|\rho(t_2)|e(t_2)\rangle-\langle g(t_2)|\rho(t_2)|g(t_2)\rangle]/2$, where $|e(t_2)\rangle$ and $|g(t_2)\rangle$ denote the excited and ground eigenstates of $H_h$, respectively.

Since the Hamiltonian is fixed during the hot isochoric stroke, the heat absorbed from the hot reservoir is given by the internal energy difference between its two endpoints:
\begin{equation}
\langle q_h\rangle=E(t_2)-E(t_1).
\label{eb8}
\end{equation}

Substituting Eqs.~\eqref{eb3} and \eqref{eb6} into Eq.~\eqref{eb8}, we obtain
\begin{equation}
\begin{aligned}
\langle q_h\rangle
=[\langle n(t_2)\rangle-\langle n(t_0)\rangle(1-2\zeta_{dr})]\omega_h.
\end{aligned}
\label{eb9}
\end{equation}

The factor $(1-2\zeta_{dr})$ accounts for the residual excitation generated during the finite-time compression stroke.

After the hot isochoric stroke, the system undergoes a unitary expansion from $t_2$ to $t_3$. During this stroke, the Hamiltonian changes from $H_h$ to $H_c$, and the density matrix evolves according to $\rho(t_3)=U_{hc}\rho(t_2)U_{hc}^{\dagger}$, where $U_{hc}$ denotes the unitary evolution operator during the expansion. The internal energy at the end of this stroke is $E(t_3)=\mathrm{Tr}[\rho(t_3)H_c]$. Expanding the density matrix in the instantaneous energy eigenbasis at $t_2$, we obtain
\begin{widetext}
\begin{equation}
\begin{aligned}
E(t_3)
={}&\sum_{ii'}\rho(t_2)^{ii'}
\sum_j\varepsilon_c^j
U_{hc}^{ji}U_{hc}^{\dagger i'j}=-\frac{\omega_c}{2}\Big[
\langle g(t_2)|\rho(t_2)|g(t_2)\rangle
(1-\zeta_{dr})+\langle e(t_2)|\rho(t_2)|e(t_2)\rangle
\zeta_{dr}\\
&+U_{hc}^{ge}\langle e(t_2)|\rho(t_2)|g(t_2)\rangle
U_{hc}^{gg\dagger}+U_{hc}^{gg}\langle g(t_2)|\rho(t_2)|e(t_2)\rangle
U_{hc}^{eg\dagger}\Big]+\frac{\omega_c}{2}\Big[
\langle g(t_2)|\rho(t_2)|g(t_2)\rangle
\zeta_{dr}\\
&+\langle e(t_2)|\rho(t_2)|e(t_2)\rangle
(1-\zeta_{dr})+U_{hc}^{eg}\langle g(t_2)|\rho(t_2)|e(t_2)\rangle
U_{hc}^{ee\dagger}+U_{hc}^{ee}\langle e(t_2)|\rho(t_2)|g(t_2)\rangle
U_{hc}^{ge\dagger}\Big].
\end{aligned}
\label{eb12}
\end{equation}

Using the Hermiticity of $\rho(t_2)$ and the corresponding conjugate relations between the matrix elements of $U_{hc}$, Eq.~\eqref{eb12} can be written as
\begin{equation}
\begin{aligned}
E(t_3)
={}&-\frac{\omega_c}{2}\Big\{
\langle g(t_2)|\rho(t_2)|g(t_2)\rangle
(1-\zeta_{dr})+\langle e(t_2)|\rho(t_2)|e(t_2)\rangle
\zeta_{dr}+2\mathrm{Re}\!\left[
U_{hc}^{gg}\langle g(t_2)|\rho(t_2)|e(t_2)\rangle
U_{hc}^{eg\dagger}\right]\Big\}\\
&+\frac{\omega_c}{2}\Big\{
\langle g(t_2)|\rho(t_2)|g(t_2)\rangle
\zeta_{dr}+\langle e(t_2)|\rho(t_2)|e(t_2)\rangle
(1-\zeta_{dr})+2\mathrm{Re}\!\left[
U_{hc}^{eg}\langle g(t_2)|\rho(t_2)|e(t_2)\rangle
U_{hc}^{ee\dagger}\right]\Big\}.
\end{aligned}
\label{eb7}
\end{equation}

The coherence contribution can be expressed in terms of the transition amplitudes of the expansion operator. In particular,
\begin{equation}
\begin{aligned}
\mathrm{Re}\!\left[
U_{hc}^{eg}\langle g(t_2)|\rho(t_2)|e(t_2)\rangle
U_{hc}^{ee\dagger}\right]=\mathrm{Re}\!\Big[
\langle e(t_3)|U_{hc}|g(t_2)\rangle\langle g(t_2)|\rho(t_2)|e(t_2)\rangle\langle e(t_2)|U_{hc}^{\dagger}|e(t_3)\rangle
\Big].
\end{aligned}
\label{eb14}
\end{equation}
\end{widetext}
Using the relations between the transition amplitudes for the corresponding expansion protocol,
$\mathrm{Re}[\langle e(t_2)|U_{hc}^{\dagger}|e(t_3)\rangle]
=\mathrm{Re}[\langle g(t_2)|U_{hc}^{\dagger}|g(t_3)\rangle] $ and $
\mathrm{Re}[\langle e(t_3)|U_{hc}|g(t_2)\rangle]
=-\mathrm{Re}[\langle e(t_2)|U_{hc}^{\dagger}|g(t_3)\rangle],$
the second coherence contribution in Eq.~\eqref{eb7} is the negative of the first. Thus, we define
\begin{equation}
\begin{aligned}
\xi_{hc}
&={}\mathrm{Re}\!\left[
U_{hc}^{gg}\langle g(t_2)|\rho(t_2)|e(t_2)\rangle
U_{hc}^{eg\dagger}\right]\\
&=-\mathrm{Re}\!\left[
U_{hc}^{eg}\langle g(t_2)|\rho(t_2)|e(t_2)\rangle
U_{hc}^{ee\dagger}\right].
\end{aligned}
\label{eb16}
\end{equation}
Substituting Eq.~\eqref{eb16} into Eq.~\eqref{eb7} and using the definition of $\langle n(t_2)\rangle$, we obtain
\begin{equation}
\begin{aligned}
E(t_3)=[\langle n(t_2)\rangle(1-2\zeta_{dr})-2\xi_{hc}]\omega_c.
\end{aligned}
\label{eb17}
\end{equation}

Since no heat is exchanged during the unitary expansion, its average work is
\begin{equation}
\begin{aligned}
\langle\mathrm{w}_{hc}\rangle
&=E(t_3)-E(t_2)\\
&=\langle n(t_2)\rangle
[(1-2\zeta_{dr})\omega_c-\omega_h]-2\omega_c\xi_{hc}.
\end{aligned}
\label{eb18}
\end{equation}

The total work is the sum of the work performed during the two unitary strokes:
$\langle\mathrm{w}_{\mathrm{tot}}\rangle
=\langle\mathrm{w}_{ch}\rangle+\langle\mathrm{w}_{hc}\rangle$.
Using Eqs.~\eqref{eb5} and \eqref{eb18}, we obtain
\begin{equation}
\begin{aligned}
-\langle\mathrm{w}_{\mathrm{tot}}\rangle_{\mathcal{A}}
&=(\langle n(t_2)\rangle_{\mathcal{A}}
-\langle n(t_0)\rangle)(\omega_h-\omega_c)\\
&+2(\langle n(t_0)\rangle\omega_h
+\langle n(t_2)\rangle_{\mathcal{A}}\omega_c)\zeta_{dr}+2\omega_c\xi_{hc}.
\end{aligned}
\label{eb19}
\end{equation}

The first term is the quasistatic contribution. The second term describes the internal-friction contribution due to nonadiabatic transitions. The third term accounts for the coherence contribution. This expression is Eq.~(\ref{wf}) of the main text.

For the STA protocol $\mathcal{B}$, the counterdiabatic driving suppresses both nonadiabatic transitions and coherence, giving $\zeta_{dr}=\xi_{hc}=0$. For the EPS protocol $\mathcal{C}$, destructive interference generated by $U_{\mathrm{EPS}}$ yields $|\langle e(t_1)|U_{ch}|g(t_0)\rangle|^2=0$ and $\xi_{hc}=0$. Thus, substituting these conditions into Eq.~(B12), we obtain the total work for both protocols, which is identical to Eq.~(\ref{wbc}) of the main text:
\begin{equation}
-\langle \mathrm{w}_{\mathrm{tot}}\rangle_{\mathcal{B},\mathcal{C}}
=
(\langle n(t_2)\rangle_{\mathcal{B},\mathcal{C}}
-\langle n(t_0)\rangle)(\omega_h-\omega_c).
\label{eb13}
\end{equation}

We finally derive the heat absorbed during the hot isochoric stroke for the three protocols. Since the Hamiltonian remains fixed at $H_h$ throughout this stroke, the heat is determined solely by the internal energy difference between its endpoints, as given by Eq.~\eqref{eb8}.

For the conventional protocol $\mathcal{A}$, the heat absorbed from the hot reservoir follows from Eqs.~\eqref{eb3} and \eqref{eb6}:
\begin{equation}
\langle q_h\rangle_{\mathcal{A}}
=[\langle n(t_2)\rangle_{\mathcal{A}}
-\langle n(t_0)\rangle(1-2\zeta_{dr})]\omega_h.
\label{eb22}
\end{equation}

For the STA and EPS protocols, nonadiabatic transitions during compression are suppressed, yielding $\zeta_{dr}=0$. The corresponding heat input is therefore
\begin{equation}
\langle q_h\rangle_{\mathcal{B},\mathcal{C}}
=[\langle n(t_2)\rangle_{\mathcal{B},\mathcal{C}}
-\langle n(t_0)\rangle]\omega_h.
\label{eb23}
\end{equation}

The above expressions correspond to Eqs.~(\ref{qh}) and (\ref{qhCD}) of the main text, respectively.

\end{document}